\documentclass[aps,twocolumn,pra,superscriptaddress,nofootinbib]{revtex4-2}
\pdfoutput=1

\usepackage[utf8]{inputenc}
\usepackage{amsmath,amssymb,amsthm,mathtools}
\usepackage{physics}
\usepackage{bm}
\usepackage{dsfont}
\usepackage{graphicx}
\usepackage{booktabs}
\usepackage{tikz}
\usetikzlibrary{arrows.meta}
\usepackage{xcolor}
\usepackage{comment}
\usepackage{algorithm}
\usepackage{algpseudocode}
\usepackage{natbib}
\usepackage[normalem]{ulem}

\usepackage{caption}
\usepackage{subcaption}
\DeclareCaptionJustification{fulljustified}{%
  \leftskip=0pt \rightskip=0pt \parfillskip=0pt plus 1fil\relax}
\usepackage{hyperref}

\newcommand{\cB}{\mathcal{B}}
\newcommand{\cX}{\mathcal{X}}
\newcommand{\id}{\mathds{I}}
\newcommand{\logtwo}{\log_2}

\newtheorem{theorem}{Theorem}
\newtheorem{lemma}{Lemma}
\newtheorem{proposition}{Proposition}
\newtheorem{remark}{Remark}

\makeatletter
\newcommand{\appendixtableofcontents}{%
  \begingroup
  \let\fullcontentsline\contentsline
  \let\contentsline\@gobblefour
  \def\appendix@toc{%
    \let\contentsline\fullcontentsline
  }%
  \tableofcontents
  \endgroup
}
\makeatother

\begin{document}

\title{Practical semi-device-independent quantum random number generation \\ robust to information leakage}

\author{Thomas Brunet}\thanks{These authors contributed equally}  \affiliation{University of Geneva, Department of Applied Physics, Geneva, Switzerland}
\affiliation{Lucerne School of Computer Science and Information Technology, Lucerne University of Applied Science and Arts, Rotkreuz, Switzerland}

\author{Ana Bl\'azquez-Co\'ido}\thanks{These authors contributed equally}  \affiliation{Vigo Quantum Communication Center, University of Vigo, Vigo E-36310, Spain}
\affiliation{Escuela de Ingeniería de Telecomunicación, Department of Signal Theory and Communications, University of Vigo, Vigo E-36310, Spain}
\affiliation{AtlanTTic Research Center, University of Vigo, Vigo E-36310, Spain}

\author{Sadra Boreiri}\thanks{These authors contributed equally}  \affiliation{University of Geneva, Department of Applied Physics, Geneva, Switzerland}

\author{Maria Ana Pereira}\thanks{These authors contributed equally}  \affiliation{University of Geneva, Department of Applied Physics, Geneva, Switzerland}

\author{Mingsong Wu}  \affiliation{University of Geneva, Department of Applied Physics, Geneva, Switzerland}

\author{Rob Thew}  \affiliation{University of Geneva, Department of Applied Physics, Geneva, Switzerland}
\affiliation{Geneva Quantum Centre, University of Geneva, Switzerland}

\author{Davide Rusca} \affiliation{Vigo Quantum Communication Center, University of Vigo, Vigo E-36310, Spain}
\affiliation{Escuela de Ingeniería de Telecomunicación, Department of Signal Theory and Communications, University of Vigo, Vigo E-36310, Spain}
\affiliation{AtlanTTic Research Center, University of Vigo, Vigo E-36310, Spain}

\author{Pavel Sekatski}  \affiliation{University of Geneva, Department of Applied Physics, Geneva, Switzerland}
\affiliation{Geneva Quantum Centre, University of Geneva, Switzerland}

\author{Nicolas Brunner}
\affiliation{University of Geneva, Department of Applied Physics, Geneva, Switzerland}
\affiliation{Geneva Quantum Centre, University of Geneva, Switzerland}

\date{\today}

\begin{abstract}
We develop a semi-device-independent model for certifying true quantum randomness in a prepare-and-measure scenario which takes into account possible leakage of information from both the preparation and measurement devices. Our model requires two assumptions on the prepared states: (i) a lower bound on their distinguishability, quantified by their fidelity (overlap), and (ii) an upper bound on their entropy. We present a security analysis and compare two methods deriving bounds on the certified entropy, the first based on min-entropy and the second bounding the Shannon entropy. We illustrate the practical relevance of the model via two quantum optics implementations: on-off keying and phase-shift keying. A finite-size analysis is performed via the generalized entropy accumulation theorem. Our framework extends previous approaches to overlap-based randomness certification to a scenario with source fluctuations and leakage.
\end{abstract}

\maketitle

\section{Introduction}

Randomness is a fundamental resource for science and technology, underpinning applications ranging from cryptography and secure communication to large-scale simulations and artificial intelligence. Quantum systems are ideally suited for delivering high-quality randomness, due to the intrinsic indeterminacy of measurement outcomes. Quantum random number generators (QRNGs) exploit this feature to produce numbers that are fundamentally unpredictable \cite{Herrero2017,Bera2017}. Furthermore, randomness can be certified and quantified using rigorous methods. In the device-independent (DI) framework, such certification relies solely on observed statistics and typically on the violation of a Bell inequality \cite{Pironio2010,colbeckPhD2009,Acin2016}. This allows for randomness certification without relying on a detailed description of the devices. In practice, DI protocols have been demonstrated \cite{Pironio2010,Christensen2013,Bierhorst2018,Liu2018}, yet they remain experimentally demanding, which limits their practical deployment.

Semi-device-independent (SDI) approaches have emerged as a compelling compromise between the usual ``device-dependent'' scenario (where devices are characterized a priori), and the fully DI scenario where devices are untrusted \cite{brask2026}. The idea is to facilitate the experimental implementation, while maintaining a high level of security inspired by the concepts of the DI approach. Notably, SDI protocols can be implemented in a prepare-and-measure scenario \cite{Pawlowski2011,Li2011}, and hence avoid the complication of a Bell test with a source of entanglement. To do so, they require an additional assumption for partially characterizing elements of the setup.

Different approaches have been proposed along these lines, exploring the trade-off between experimental feasibility and security, see \cite{brask2026} for an overview. First, SDI QRNGs have been realized in a scenario where an upper bound on the dimension of the measured system is assumed \cite{Li2011,lunghi2015}. In turn, alternative models, arguably better suited to optical platforms, rely on bounding the distinguishability of different prepared states \cite{Brask2017}, or assuming an upper bound on their energy or photon-number \cite{VanHimbeeck2017,Roch2025PRL}. Other approaches have also been developed, where assumptions on the state preparation device are replaced by considering a fully characterized measurement device, see e.g. \cite{Vallone2014,sourcediqkd}. All these approaches have been demonstrated experimentally with good performance, comparable to certain commercial (device-dependent) QRNGs, see e.g. \cite{Rusca2019,Rusca2020,Avesani2021,Bertapelle2025,Zhang2026,Lu2026} and \cite{brask2026} for a review. SDI protocols have also been developed for other tasks, most notably quantum key distribution \cite{Pawlowski2011,Woodhead2015,RDIQKD,Ioannou2022}.

Further work has been devoted to improving the security analysis of SDI QRNG models, see e.g. \cite{Roch2025,Davino2026,Pueyo2026,Hahn2026}, as well as to understanding their relation \cite{Pauwels2025}. The model of Ref.~\cite{vanhimbeeck2019} assumes an upper bound on the mean energy of the prepared states, plus a non-degenerate gapped ground state. It is well tailored to photonic setups, in which case the assumptions can be expressed in terms of a lower bound of the overlap of the states with the vacuum state, which provides here a reference state. 
Alternatively, the approach of Ref.~\cite{Brask2017} directly assumes a lower bound on the overlap between prepared states, without involving any reference state. However, so far, this approach has been limited to pure state preparations, which in practice would require further (undesirable) assumptions about the purification of the system. In particular, this approach cannot take into account possible classical fluctuations and randomness in the source, e.g. used to create mixed states, and instead considers specific purifications.

In the present work, we address this problem by presenting an SDI QRNG model which tolerates information leakage from the source. We consider a minimal prepare-and-measure setup where the source prepares one out of two possible quantum states that are transmitted to a measurement device, which returns a discrete outcome. Our security model is based on two key ingredients. First, we bound the fidelity between the two produced states, hence imposing a restriction on how well they can be distinguished from each other. Second, we explicitly account for a possible information leakage from the source by assuming an upper bound on the average entropy of the produced states. The measurement device is basically uncharacterized, except that we demand that its internal state is independent of the source's input and output (including the possible leakage). Overall, our model allows one to certify the generation of true quantum randomness, and separate it from classical randomness originating from fluctuations in the source and measurement devices. This is important in practice, since fluctuations are unavoidable due to technical noise, e.g. intensity fluctuations or mode mismatch.

On the more technical side, we use and compare two different methods for the estimation of the entropy, namely the standard method for bounding the min-entropy (adapted from \cite{Brask2017}) and the method of Brown, Fawzi and Fawzi~\cite{BFF} for lower bounding the conditional von Neumann entropy from the observed data (adapted from \cite{Roch2025}). While the BFF approach is expected to be better (hence higher rates), we identify situations where the implemented BFF relaxation is weaker than the min-entropy approach. We also investigate the impact of finite-size statistics using the generalized entropy accumulation theorem \cite{geat}. 

We consider two practical protocols for implementing our model, based on optical sources producing coherent states. First, the so-called ``on-off keying'' protocol, where the measurement is a simple (click/no-click) detector. Second, the binary phase-shift keying (BPSK) protocol, where the measurement is a homodyne detector. For each model, we illustrate the influence of source leakage and compare the min-entropy and BFF methods for entropy certification. Finally, we report on two experiments, considering both on-off keying and BPSK, achieving increased rates for randomness generation while relying on weaker assumptions for the security model.

\section{Security model for randomness certification}\label{sec:security}

\begin{figure}[t]
{\centering

\pgfmathsetmacro{\figscale}{0.96*\linewidth/(13.1cm)}

\begin{tikzpicture}[
  scale=\figscale,
  line width=0.95pt,
  line join=round,
  font=\fontsize{13}{15}\selectfont,
  classical/.style={
    line width=0.65pt,
    double=white,
    double distance=1.1pt,
    -{Stealth[length=2.4mm,width=2.1mm]}
  },
  quantum/.style={
    line width=1.8pt,
    -{Stealth[length=2.8mm,width=2.5mm]}
  },
  classical label/.style={
    inner sep=0pt,
    outer sep=0pt,
    text height=1.7ex,
    text depth=0.4ex
  }
]
  \def\W{1.4}
  \def\H{0.8}
  \def\d{0.4}
  \def\SL{2.0}
  \def\DL{11.5}
  \def\xfrac{0.36}
  \def\CL{0.90}

  \coordinate (Sleft)   at (\SL,0);
  \coordinate (Stop)    at ({\SL+\W}, \H);
  \coordinate (Sbottom) at ({\SL+\W},-\H);
  \coordinate (Sq)      at ({\SL+\W}, \d);
  \coordinate (Smu)     at ({\SL+\W},-\d);

  \coordinate (Xin)
    at ({\SL+\xfrac*\W},{\xfrac*\H});
  \coordinate (Xstart)
    at ({\SL+\xfrac*\W},1.50);

  \coordinate (Dtop)    at (\DL, \H);
  \coordinate (Dq)      at (\DL, \d);
  \coordinate (Dlambda) at (\DL,-\d);
  \coordinate (Bout)
    at ({\DL+\W*cos(65)},{-\H*sin(65)});

  \draw[opacity=0]
    (1.40,-1.10) rectangle (13.10,1.10);

  \draw (1.70,-1.10) rectangle (5.20,1.10);
  \draw (9.60,-1.10) rectangle (13.10,1.10);

  \draw (Sleft) -- (Stop) -- (Sbottom) -- cycle;

  \draw (Dtop)
    arc[
      start angle=90,
      end angle=-90,
      x radius=\W cm,
      y radius=\H cm
    ]
    -- cycle;

  \draw[quantum]
    (Sq)
    -- node[above=0.8mm,inner sep=0.5pt] {$\rho_x$}
    (Dq);

  \draw[classical]
    (Xstart) node[above=1.2mm] {$x$} -- (Xin);

  \draw[classical]
    (Smu) -- ++(\CL,0)
    node[classical label,right=0.8mm] {$\mu$};

  \draw[classical]
    ({\DL-\CL},-\d)
    node[classical label,left=0.8mm] {$\lambda$}
    -- (Dlambda);

  \draw[classical]
    (Bout) -- ++(0,-0.85)
    node[below=1.2mm] {$b$};

  \node[below=2.5mm] at (3.45,-1.10) {source};
  \node[above=2.5mm] at (11.35,1.10) {detector};

\end{tikzpicture}
}
\caption{
Illustration of the security model.
For input $x$, the source emits
$\rho_x=\operatorname{Tr}_S[\rho^{(x)}_{SQ}]
=\sum_\mu p(\mu|x)\Psi_Q^{(x,\mu)}$,
with the ensemble label $\mu$ stored in $S$.
The detector is controlled by $\lambda$, stored
in $\Lambda$, and produces output $b$.
Single and double arrows denote quantum systems
and classical variables, respectively.
The target entropy is $H(B|X\Lambda S)$.
}
\label{fig:security-model}
\end{figure}
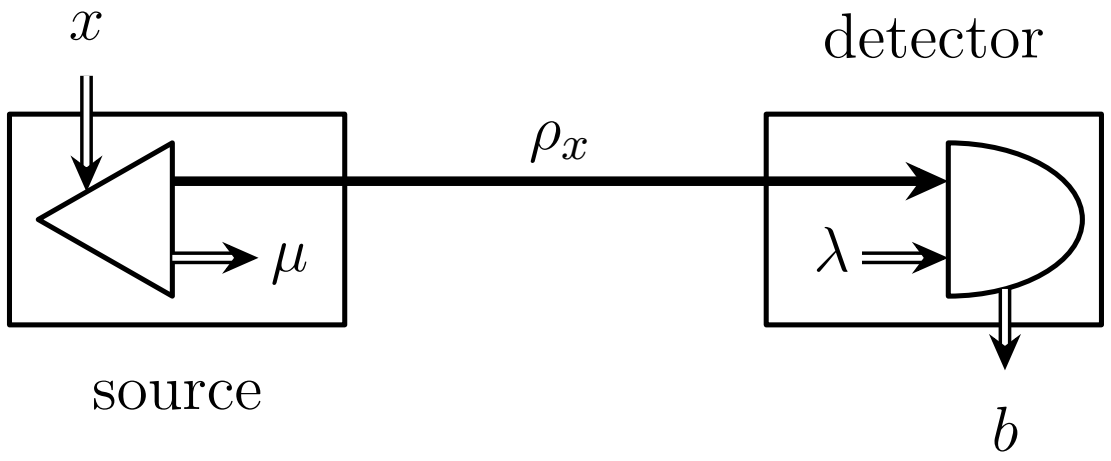

Before moving to the technical part, let us recall the motivation behind our SDI QRNG protocol. We consider a scenario where the quantum devices are prone to errors, due to e.g.~malfunctioning or aging, yet remain partially characterized. The goal is to allow the user to verify in real time the continuous generation of intrinsic quantum randomness, and separate it from undesired classical fluctuations originating from a malfunctioning device, as illustrated in Fig.~\ref{fig:security-model}. The approach of Ref.~\cite{Brask2017} could address this question by considering a scenario where the measurement device features an (unknown) internal state, represented by a classical variable. However, the security analysis considered that the preparation device produced pure states, i.e. not allowing for classical randomness in the source. Here we fill this gap by presenting a model in which source side-information can be taken into account.

We consider a prepare-and-measure scenario as depicted in Fig.~\ref{fig:security-model}. A first party, Alice, holds the preparation device, while a second party, Bob, holds the measurement device. Upon receiving a binary input $x=0,1$, Alice's device produces a state \(\rho_x\). Note that the input $x$ does not need to be fundamentally unpredictable here; however, we must assume that it is independent of the state of the measurement device\footnote{In practice, a pseudorandom $x$ can be generated algorithmically.}. In order to make the scenario non-trivial, we must assume a limit on the distinguishability of the two states $\rho_0$ and $\rho_1$, to prevent the receiver from retrieving the full information about Alice's input $x$ by measuring $\rho_x$. Formally, we impose a lower bound on the fidelity of the two states, i.e.
\begin{equation}\label{eq: fidelitybound}
F(\rho_0,\rho_1) = \| \sqrt{\rho_0}\sqrt{\rho_1}\|_1\ge \delta
\end{equation}
where $\delta$ is a parameter of the model. 

In order to be able to certify randomness, we require an extra assumption on the emitted states $\rho_x$. Without this, any apparent output randomness can originate entirely from classical fluctuations inside the preparation device; see Appendix~\ref{app:security_mixed_states}. In contrast to previous works \cite{Brask2017,Roch2025}, which assumed the emitted states to be pure, we will assume a bound on the entropy of the emitted states. Specifically, we model fluctuations in the preparation device by introducing a classical register $S$, correlated with $\rho_x$. We then write the joint state of the quantum system (denoted as $Q$ from now on) and the register $S$ as
\begin{align}
\rho^{(x)}_{SQ} &=
\sum_\mu p(\mu|x)\,[\mu]_S \otimes \Psi^{(x,\mu)}_Q.
\end{align}
where $\Psi^{(x,\mu)}_Q $ is assumed to be pure without loss of generality. The variable $\mu$ denotes the internal state of the preparation device, capturing possible fluctuations, distributed according to $p(\mu|x)$. The state of the register is denoted $[\mu]_S:=\ketbra{\mu}_S$. From this we obtain the following expression for the state of system $Q$ 
\begin{equation}
\rho_x =\Tr_S[\rho^{(x)}_{SQ}]=\sum_\mu p(\mu|x)\,\Psi^{(x,\mu)}_Q.
\label{eq:source_cq_app}
\end{equation}
To bound the source mixedness, we assume an upper bound on the average entropy of the states, or equivalently 
on the  mutual information between the system and the register, conditional on $X$,
\begin{align}\label{eq: I(Q:S)}
I(Q:S|X)
= \sum_x p(x) H(\rho_x) \leq h_{\rm src},
\end{align}
where the input distribution $p(x)$ is fixed, see Appendix~\ref{app:source_model_purification} for details.

In turn, we model the internal state of Bob's measurement device by a classical random variable $\lambda$, distributed according to some probability distribution $p(\lambda)$, independent of $x$, $Q$ and $S$. The device performs a measurement, described by a POVM $B_{b|\lambda}$, satisfying $B_{b|\lambda}\geq 0$ and $\sum_b B_{b|\lambda} = \openone$ for all $\lambda$ and $b$. 

The statistics observed by the parties are given by 
\begin{equation} \label{data}
p(b|x) = \sum_\lambda p(\lambda) \Tr [\rho_x B_{b|\lambda}].
\end{equation}
Our main task is to certify a lower bound on the randomness of the output $b$. Importantly, we want to separate the true quantum randomness in the output from the classical randomness potentially originating from the (fluctuating) internal degrees of freedom of the preparation and measurement devices, represented by systems $S$ and $\Lambda$. Specifically, we aim to lower bound the conditional entropy $H(B|X\Lambda S)$.

We start by considering adequate purifications of the states $\rho_x$. To do so, we introduce an auxiliary system $E$ and define the purifications $\Psi_x = \ket{\Psi_x}\bra{\Psi_x}$ on the joint system $QE$ such that $\tr_E (\Psi_x)= \rho_x$. By Uhlmann's theorem~\cite{uhlmann1976transition} these can be chosen to saturate the fidelity bound, i.e. $|\braket{\Psi_0}{\Psi_1}|=F(\rho_0,\rho_1) \geq \delta$. Then, the states $\rho_{QS}^{(x)}$ can always be prepared from $\Psi_x$ by a local measurement of the auxiliary system $E$, that may depend on $x$.  Using this fact and the data-processing inequality, we prove in Appendix~\ref{app:security_mixed_states} the following lower bound
\begin{equation}\label{eq: bound H}
H(B|X \Lambda S) \ \ge\ H(B|X \Lambda) \ -
h_{\rm src}
\end{equation}
where the entropy $H(B|X \Lambda)$ refers to the state
\begin{equation}\label{eq: state rho_BXL}
\rho_{BX\Lambda} = \sum_{b,x,\lambda} p(x)p(\lambda) \Tr[\Psi_x \big(  B_{b|\lambda}\otimes \id_E\big)] \,    [b,x,\lambda]_{BX\Lambda},
\end{equation}
with the short notation $[r]_R := \ketbra{r}_R$. Since $h_{\rm{src}}$ is bounded by assumption, our main task is now to bound the term $H(B|X \Lambda)$. In the next section, we present two different approaches for doing this. Crucially, the classical state $\rho_{BX\Lambda}$ in Eq.~\eqref{eq: state rho_BXL} is obtained by measuring one of the two pure states $\ket{\Psi_0}$ or $\ket{\Psi_1}$, which only span a two-dimensional Hilbert space.

\section{Bounding the entropy}

In the previous section, we have identified our main task as bounding $H(B | X \Lambda)$ of the state in Eq.~\eqref{eq: state rho_BXL}. This state is constrained by (i) the assumption on the fidelity $|\braket{\Psi_0}{\Psi_1}|\geq \delta$, and (ii) the observed measurement statistics in Eq.~\eqref{data}. We consider two approaches for this task. After that, we discuss the analysis of finite-size effects.

\subsection{Min-entropy route}

\label{sec: min-ent route}

The first approach consists of using the conservative bound based on the min-entropy: \(H(B|X,\Lambda)\geq H_{\min}(B|X,\Lambda)\). For a classical $B$, the latter is tightly related~\cite{konig2009operational}
to the probability $p_g$ of guessing the output $B$ when having full information on $X$ and $\Lambda$
\begin{equation}
-\log p_g = H_{\min}(B|X,\Lambda),
\end{equation} 
with the logarithm in base two here and below. Formally, the guessing probability can be expressed as
\begin{equation}
p_g = \sup_{p(\lambda),\, B_{b|\lambda}} \; \sum_x p(x) \sum_\lambda p(\lambda)\, \max_b \, \mathrm{Tr}\!\left[\Psi_x \big(B_{b|\lambda}\otimes \id_E\big) \right].
\label{eq:pg-main}
\end{equation}
This quantity, under the relevant constraints, can be bounded efficiently via semi-definite programming (SDP); details of the derivation are provided in Appendix~\ref{app:hmin_app}.\\

Finally, the dual SDP yields a linear upper bound on $p_g$ in terms of the observed statistics $p(b|x)$. The latter can be lifted to an affine lower bound on the per-round entropy 
\begin{equation}\label{eq: affine LB}
    H(B|X\Lambda)\geq  c+ \sum_{b,x} \nu_{b,x} \, p(b|x),
\end{equation}
 see Eq.~\eqref{eq: affinie Hmin} in the Appendix. Such an affine bound on the entropy is the main ingredient for certifying randomness in practice, i.e. in the finite-size and potentially non-i.i.d. regime, see Sec~\ref{sec: finite size main} below.

\subsection{BFF route}

\label{sec: BFF route}

While min-entropy bounds are valid and efficiently computable, they are generally conservative. A more recent approach is to use the technique of Brown–Fawzi–Fawzi (BFF) \cite{BFF}, which provides a hierarchy of converging SDP relaxations for bounding directly the Shannon entropy 
$H(B|X,\Lambda) $.

 The key idea is to approximate the logarithm (in the conditional entropy) via a Gauss–Radau quadrature, yielding an efficiently solvable SDP whose solution converges to the exact entropy in the limit of the hierarchy level. In principle, this allows us to certify higher randomness rates than with the min-entropy, while retaining computational tractability.\\

Let $m \in \mathbb{N}$, and let $t_1,\ldots,t_m$ and $w_1,\ldots,w_m$ be the nodes and weights
of an $m$-point Gauss--Radau quadrature\footnote{A Gaussian quadrature rule approximates an integral 
$$\int_a^b f(x)\,dx \approx \sum_i w_i f(t_i),$$ 
where \(w_i\) are the \emph{weights} and \(t_i\) the \emph{nodes}.} on $[0,1]$ with
\(t_m = 1\). For each hierarchy level $m$, the entropy $H(B|X,\Lambda)$ can be lower-bounded by:
\begin{equation}
\begin{split}
     c_m + \sum_{i=1}^{m-1} \frac{w_i}{t_i \ln 2} 
     \min_{M_b,\xi_b^{ax},\theta_b^{ax}} 
     \sum_{a,x} p(x)\,\Tr\Big[ \Psi_{x} \big(&2\xi_a^{ax} \\
     + (1-t_i)\theta_a^{ax}
     &+ t_i \sum_b \theta_b^{ax} \big)\Big]
\end{split}
\label{eq:classicalBFF}
\end{equation}
where  $c_m = \sum_{i=1}^{m-1} \frac{w_i}{t_i \ln 2}$, and the $M_b,  \xi_b^{ax},\theta_b^{ax}$ are $2\times2$ complex matrices over which the optimization is performed with the following constraints
\begin{align*}
    \begin{pmatrix}
        M_b & \xi_b^{ax}\\
        \xi_b^{ax} &\theta_b^{ax}
    \end{pmatrix}& \succeq 0, \quad \sum_bM_b =\mathds{1}, \quad \text{Tr}[\rho_xM_b] = p(b|x),  \\\sum_b\xi_b^{ax} &= \frac{1}{2}\text{Tr}\Big[\sum_b\xi_b^{ax}\Big]\mathds{1},\quad \sum_b\theta_b^{ax} = \frac{1}{2}\text{Tr}\Big[\sum_b\theta_b^{ax}\Big]\mathds{1}
\end{align*}

This optimization problem corresponds to an SDP that can be solved efficiently. The dual SDP provides a lower bound on the per-round entropy, as in Eq.~\eqref{eq: affine LB}, affine in the probabilities $p(b|x)$, see Eq.~\eqref{eq:dual_single_node} in the Appendix. This is the bound used for finite-statistics analysis discussed next.

\subsection{Finite-size effects}
\label{sec: finite size main}

To quantify the randomness generated in a finite experiment of $N$ rounds, we use the smooth
min-entropy of the output string. By the leftover hash lemma~\cite{tomamichel2011leftover},
privacy amplification extracts from $B^N=B_1\dots B_N$ a bitstring of length
\begin{equation}
\ell=\Big\lfloor H_{\min}^\epsilon(B^N|X^N \Lambda^N S^N)-2 \log(1/\epsilon_{\rm PA})\Big\rfloor
\end{equation}
that is approximately uniform and independent of the adversary. ``Approximately'' is quantified
by the soundness parameter $\epsilon_{\rm sound}=\epsilon_{\rm acc}+2\epsilon+\epsilon_{\rm PA}$,
which bounds the probability that the protocol accepts and outputs a string distinguishable from an ideal one. In our analysis $\epsilon_{\rm sound}=3\times10^{-8} + \epsilon_{PA}$ (see Appendix~\ref{app:finite_size}).

To bound the smooth min-entropy without assuming i.i.d.\ rounds, we apply the generalized entropy
accumulation theorem (GEAT)~\cite{geat}. Its main ingredient is a fixed, affine lower bound on the
single-round entropy,
\begin{equation}\label{eq: mintradof}
    H(B|X\Lambda S)\geq f(q):=\left(c+ \sum_{b,x} \nu_{b,x} \, \frac{q(b,x)}{p(x)}\right) - h_{\rm src},
\end{equation}
in terms of the expected single-round statistics $q(b,x)=p(x)p(b|x)$, with $p(x)$ fixed. The term
in parentheses is obtained from a feasible point of the dual SDP, for both the min-entropy and the
BFF approach, which guarantees that the bound is valid for all $p(b|x)$. To account for source
fluctuations we subtract $h_{\rm src}$ using Eq.~\eqref{eq: bound H}, where the source-entropy
bound is assumed to hold in every round, conditioned on the previous rounds. In Ref.~\cite{geat},
$f$ is called the min-tradeoff function.

Let $n_{b,x}$ denote the number of rounds in which the values $(x,b)$ were observed, and
${\rm freq}(b,x):=n_{b,x}/N$. The protocol accepts if
\begin{equation}\label{eq: definition Omega}
    f({\rm freq}) \geq h_{\rm th},
\end{equation}
and aborts otherwise. The threshold $h_{\rm th}$ and the function $f$ must be chosen before
performing the experiment, i.e. making them data-dependent would invalidate the bound below. For the state
conditioned on acceptance, the GEAT then bounds the smooth min-entropy accumulated over $N$ rounds
as
\begin{equation}\label{eq: main: geat}
\frac{1}{N} H_{\min}^\epsilon(B^N|X^N \Lambda^N S^N) \geq H_{\rm GEAT}=h_{\rm th}- O(1/\sqrt{N}),
\end{equation}
see Eq.~\eqref{eq:geat_bound} in Appendix~\ref{app:finite_size} for the full expression. The
finite-size correction depends on the security parameters $\epsilon$ and $\epsilon_{\rm acc}$
and on the function $f$.

In the experiments described below, the data is partitioned into blocks of size $N$. The first
block is used only to choose $f$ and $h_{\rm th}$, and each subsequent block is then
analyzed as an independent run of the protocol with these fixed choices. Concretely, we estimate
$q(b,x)\approx{\rm freq}(b,x)$ from the first block, compute $f$ from the dual SDPs of
Secs.~\ref{sec: min-ent route} and~\ref{sec: BFF route} (choosing the better bound), and set $h_{\rm th}=0.95\,f({\rm freq})$. Choosing $h_{\rm th}$ slightly below the estimated value
$f({\rm freq})$ ensures that the acceptance condition~\eqref{eq: definition Omega} is met with high
probability in the subsequent blocks, while the factor $0.95$ was chosen empirically.

\section{Implementations and experimental results}
\label{sec:implementations}

The SDI QRNG model presented above is tailored to implementations in optical setups. We now discuss two different implementations where weak coherent states are prepared by Alice. The two implementations use different encodings and a different type of measurement. The first uses photon-number encoding (on-off keying) with a single-photon detector, while the second uses BPSK with homodyne detection. In both cases, the observed input-output statistics are combined with the entropy-certification methods of Sec.~\ref{sec:security}. We start with some general considerations and then describe each implementation and its experimental demonstration in detail. Our results can be reproduced with the code and data available at \cite{qrngsdpbounds}.

\begin{figure*}[!t]
        \includegraphics[width=0.47\linewidth]{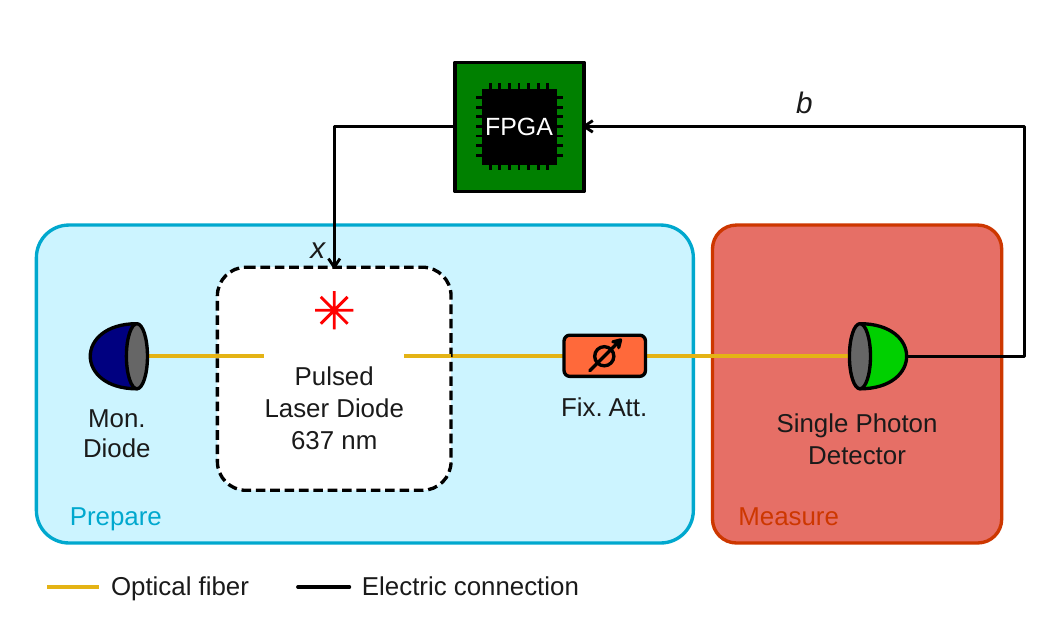}\hspace{0.05\linewidth}
  \includegraphics[width=0.47\linewidth]{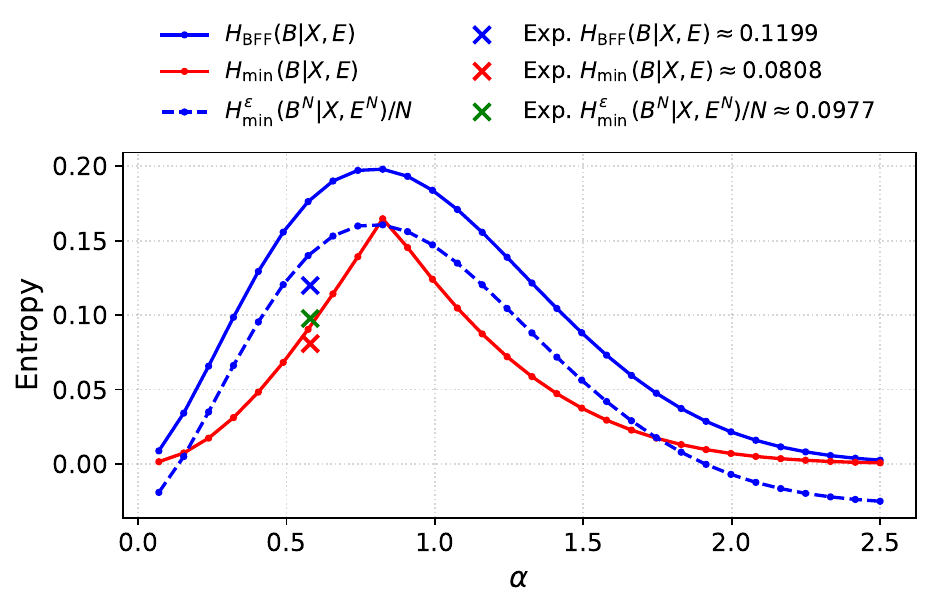}
    \caption{\textbf{On-off keying implementation.}
    (a) Experimental setup. Alice prepares either the vacuum state $\ket{0}$ or a weak coherent state $\ket{\alpha}$, and Bob measures the incoming pulse with a single-photon detector. The FPGA delivers the input $x$, hence controlling the state preparation. The detector output $b$ is recorded by the FPGA, allowing the conditional statistics $p(b|x)$ to be estimated. The monitoring photodiode provides feedback for controlling the optical pulse intensity by adjusting the laser drive current, based on a prior calibration relating the monitored optical power to the power delivered to the detector. (b) Simulation of the three routes presented to bound the entropy as a function of $\alpha$. We use a detector efficiency $\eta=0.25$, a deadtime of $t_d=34$ ns, a biased input with $p(x=1)=7/8$ and blocks of $N=10^7$ points for simulating finite-size effects. 
    We also present the experimental results obtained at $\alpha=0.58$ for comparison. }
    \label{fig:photon_number_implementation}
\end{figure*}

\subsection{Source model and fluctuations}
\label{sec: fluctiations}

We consider a pulsed laser source emitting single-mode coherent states with amplitude $\alpha\in\mathbb{C}$. Such states have the Fock-basis expansion
\begin{equation}
    \ket{\alpha}
    =
    e^{-|\alpha|^2/2}
    \sum_{n=0}^{\infty}
    \frac{\alpha^n}{\sqrt{n!}}\ket{n},
    \label{eq:coherent_state_def}
\end{equation}
so that their photon-number distribution is Poissonian with mean photon number (or intensity) $\mu =|\alpha|^2$. In the two implementations, either the intensity $\mu$ of the state, or its phase $\arg(\alpha)$ with respect to a local oscillator, is controlled and chosen independently for each successive round of the experiment. The overlap between coherent states is determined by their amplitudes
\begin{equation}
    \abs{\braket{\alpha}{\beta}}=\exp(-|\alpha-\beta|^2/2).
\end{equation}
In an idealized setup, this overlap provides the fidelity parameter $\delta$ to enter into the security analysis in Eq.~\eqref{eq: fidelitybound}.

In realistic implementations, the emitted states are affected by technical fluctuations, such as laser-power noise, phase drift, or mode mismatch. The prepared states must therefore be described by mixed states $\rho_x$, rather than ideal pure coherent states.  We now describe how their degree of mixedness can be estimated, from which we get a bound on their entropy $\sum_x p(x) H(\rho_x)\leq h_{\rm src}$.

The entropy of our laser source is dominated by amplitude fluctuations. 
To calibrate it in the experiment, we perform an independent monitoring of the laser intensity $\mu$ over time (see Appendix~\ref{app:source_entropy_calibration} for details). Neglecting the phase noise, we assume that the intensity $\mu$ corresponds to the amplitude $\alpha =\sqrt \mu$ of the coherent state. Then, the distribution of intensity is in one-to-one correspondence with that of the amplitude
\begin{equation}
\rho_x = \int   P(\alpha|x)\, \dd \alpha \, \ketbra{\alpha},
\end{equation}
with $P(\alpha|x)$ supported on $\alpha\geq 0$. The amplitude variance of the state is given by 
\begin{align}
{\rm Var}_{\rho_x}[\alpha]=\bar \mu_x -\bar \alpha_x^2 \end{align}
with $\bar \alpha_x= \int   P(\alpha|x)\dd \alpha \, \alpha$ and  $\bar \mu_x = \Tr[\rho_x a^\dag a] = \int   P(\alpha|x)\dd \alpha \, \alpha^2$.  Since a displacement $\mathcal{D}(\beta)$ of the state  (a unitary transformation) does not change its entropy, we can equivalently consider a mixture of coherent states  $\tilde \rho_x = \mathcal{D}(-\bar \alpha_x) \rho_x \mathcal{D}^\dag(-\bar \alpha_x)$ with all the amplitudes shifted by the value $-\bar \alpha_x$. This state has mean photon number 
\begin{align}\nonumber
\tilde \mu_x &= \Tr[\tilde \rho_x a^\dag a] = \int   P(\alpha|x)\dd \alpha \, (\alpha-\bar \alpha_x)^2= {\rm Var}_{\rho_x}[\alpha],
\end{align}
and its entropy is upper bounded 
by that of a thermal state with the same mean photon number $H(\tilde \rho_x) \leq h_{\rm Gibbs}(\tilde \mu_x)$; in bits, the latter is given by 
\begin{align}
h_{\rm Gibbs}(\mu):= (\mu+1) \log_2(\mu+1)- \mu \log_2 \mu.
\end{align}

In the experiment, we estimate the relative fluctuation of the source 
\begin{equation}
{\rm RF}_{\rho_x}[\alpha] := \frac{{\rm Var}_{\rho_x}[\alpha]}{\bar \mu_x},
\end{equation}
which is invariant under source attenuation. We naturally assume that the relative fluctuation ${\rm RF}[\alpha]$ is independent of $x$, which only controls the  phase and attenuation of the source. This leads to the following upper bound on the source-leakage entropy
\begin{align}
    h_{\rm src} := \sum_x p(x) \, h_{\rm Gibbs}\left(\bar \mu_x \,  {\rm RF}[\alpha]\right)
\end{align}

For the two experiments, the relative fluctuation of the source is calibrated by two different methods, discussed in App.~\ref{app:source_entropy_calibration} in full detail. In the on-off keying setup it is estimated from a cross-correlation measurement of a strongly attenuated source. In the BPSK setup, the source fluctuation is estimated via
the variance of the square root of the output voltage of a linear photodetector measured on the non-attenuated source, where shot noise contributes a correction of order $1/(4\bar \mu)$ that is small enough and only makes the estimate conservative. The experimental values of $h_{\rm src}$ are reported in  Table~\ref{tab:photon_number_experimental_results}.

\subsection{On-off keying}
\label{sec:photon_number_exp}

In this first implementation, Alice prepares two weak coherent states with different amplitudes, specifically
\begin{equation}
    \ket{\psi_0}=\ket{0},
    \qquad
    \ket{\psi_1}=\ket{\alpha},
\end{equation}
with $\mu=|\alpha|^2$, and overlap 
\begin{equation}
    \delta
    =
    \abs{\braket{\psi_0}{\psi_1}}
    =
    \abs{\braket{0}{\alpha}}
    =
    \exp(-\mu/2).
    \label{eq:photon_number_overlap_main}
\end{equation}

Bob measures the incoming pulse with a single-photon detector, as shown in Fig.~\ref{fig:photon_number_implementation}(a). A click event is assigned to $b=1$, while no click is assigned to $b=0$. In an idealized implementation, the vacuum input ($x=0$) always leads to a no-click event. Output randomness comes from the other input ($x=1$) corresponding to the weak coherent state $\ket{\alpha}$, for which the click/no-click outcome is not perfectly predictable. This motivates using a biased input; specifically, in the experiment we set $p(x=1)=\frac78$.

The experimental setup is shown in Fig.~\ref{fig:photon_number_implementation}(a). It consists of a state-preparation stage and a measurement stage, both controlled by an FPGA. In the state-preparation stage, the FPGA generates inputs $x$ using a pseudorandom number generator. The input $x=1$ selects the preparation of the coherent state $\ket{\alpha}$, while $x=0$ selects the vacuum state $\ket{0}$. A pulsed laser receives the input $x\in\{0,1\}$ from the FPGA and, depending on this input, produces either a coherent pulse or the vacuum state. The weak coherent pulses are generated using a $637\,{\rm nm}$ pulsed laser operating at a repetition rate of $50\,{\rm MHz}$. The laser includes a monitoring photodiode collecting back-emitted light, which is used to monitor the laser power and hence the mean photon number $\mu$ of the emitted pulses. This monitoring allows us to verify the overlap assumption in Eq.~\eqref{eq:photon_number_overlap_main} and to adjust the laser drive current to maintain the target mean photon number, using a prior calibration of the optical path to the detector. A fixed attenuator is connected to the pigtailed output of the laser to set the mean photon number to the operating value used in the experiment. The measurement stage consists of a single-photon detector characterized by a photon-detection efficiency of approximately $25\%$, a dark-count rate of about $100\,{\rm cps}$, and a dead time of $45\,{\rm ns}$. The FPGA records the input-output pairs and computes the conditional statistics $p(b|x)$, which are then corrected for finite-statistics effects and used for entropy certification.

\begin{figure*}[t!]
        \includegraphics[width=0.47\linewidth]{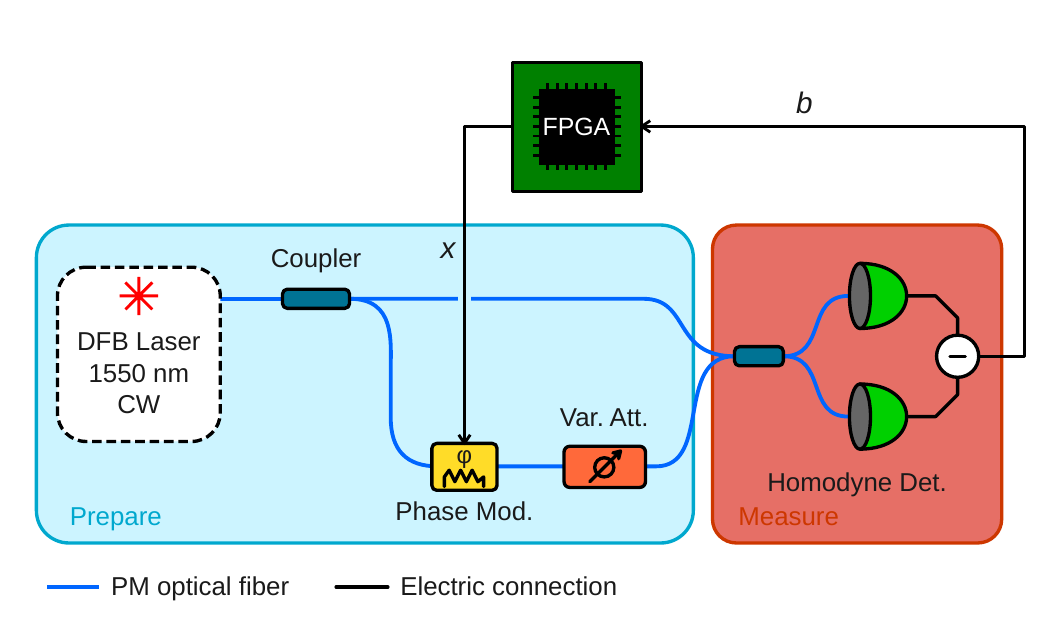}\hspace{0.05\linewidth}
        \includegraphics[width=0.47\linewidth]{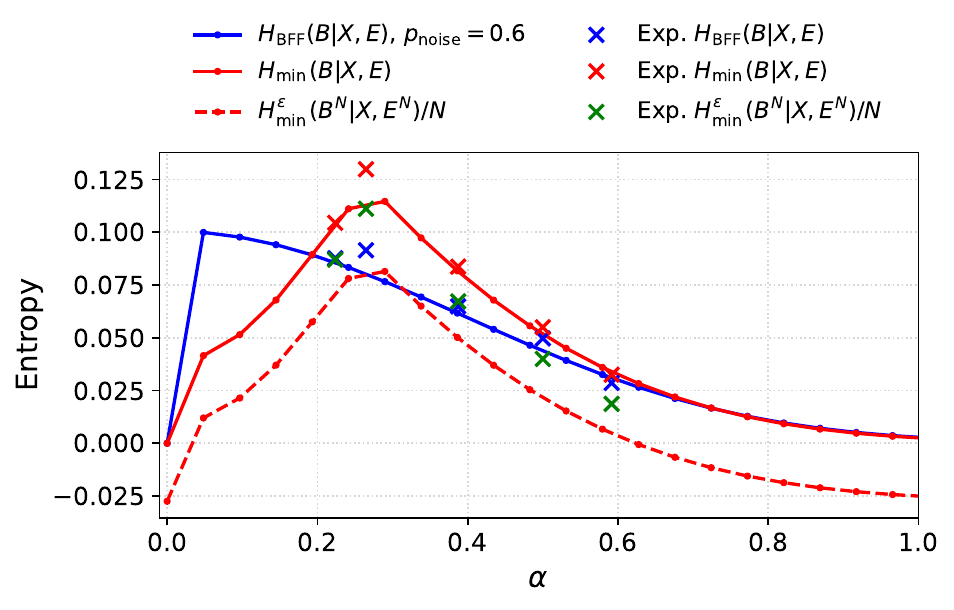}
    \caption{\textbf{BPSK implementation.}
    (a) Experimental setup. A phase modulator encodes the two coherent states based on signal $x$ generated by the FPGA, which are attenuated and measured by homodyne detection using a local oscillator derived from the same laser source. The homodyne output is then recorded by the FPGA.
     (b) Simulation of the three routes presented to bound the entropy as a function of $\alpha$. We use $p_{\rm noise}=0.6$ for simulating noise (see Appendix~\ref{app:bpsk_binary_simulations}) and $N=10^7$ points for simulating finite-size effects. We also present the experimental results obtained for $\mu=|\alpha|^2\in\{0.05,0.07,0.15,0.25,0.35\}$.}
    \label{fig:bpsk_implementation}
\end{figure*}

From the experimental data, we estimate bounds on the rates for certified randomness; all values are reported in Table~\ref{tab:photon_number_experimental_results}. We first estimate the asymptotic single-round entropy bound based on the two methods. We find that the BFF approach leads to a relative increase of about $50\%$ compared to the min-entropy; $ H_{\min}\simeq0.0808$ and $H_{\rm BFF}\simeq0.1199$, respectively. This illustrates the advantage of bounding the conditional von Neumann entropy directly rather than using the more conservative min-entropy bound. 

From these values, we then subtract the source entropy $h_{\rm src}$. For a block size $N=5\times10^7$, we then apply the GEAT to obtain the final random bit rate $H_{\rm GEAT}\simeq0.0977$. Further details are given in Appendix~\ref{app:photon_number_experiment}.

Finally, we also perform some numerical simulations of the experiment. The results are shown in Fig.~\ref{fig:photon_number_implementation}(b), where we plot the certified entropy as a function of the weak coherent state amplitude $\alpha$. For the asymptotic case, we observe that the BFF method generally provides higher rates compared to the min-entropy. For the BFF case, we also perform the finite-size analysis via GEAT.

\begin{table*}
    \begin{ruledtabular}
    \begin{tabular}{l c c c r}
        Implementation & $H_{\rm min}$ & $H_{\rm BFF}$ & $h_{\rm src}$ (bits/round) & final bitrate ($H_{\rm GEAT}$)\\
        \hline
        On-off keying ($\mu\approx0.34$) & 0.0808 & 0.1199& 4.07497$\times10^{-3}$ & 0.0977\\
        BPSK ($\mu=0.05$) & 0.1045& 0.0877& 2.10156 $\times 10^{-6}$& 0.0870\\
        BPSK ($\mu=0.07$) & 0.1299& 0.0915& 2.88492$\times10^{-6}$& 0.1111\\
        BPSK ($\mu=0.15$) & 0.0837& 0.0649& 5.90405$\times10^{-6}$& 0.0672\\
        BPSK ($\mu=0.25$) & 0.0550& 0.0497& 9.52962$\times10^{-6}$& 0.0399\\
        BPSK ($\mu=0.35$) & 0.0325& 0.0286& 13.05518$\times10^{-6}$& 0.0186\\
    \end{tabular}
    \end{ruledtabular}
         \caption{Table of experimental results. For each implementation, we provide the asymptotic rates obtained via the min-entropy approach and via BFF, the entropy correction for the source, as well as the finite-size rate via generalized entropy accumulation. While the BFF method provides better bounds for the on-off keying setup, it is interesting to note that the converse happens for the BPSK implementation.}
         \label{tab:photon_number_experimental_results}
\end{table*}

\subsection{Binary phase-shift keying (BPSK)}
\label{sec:bpsk_exp}

In the BPSK implementation, Alice encodes the binary input $x$ in two coherent states with the same intensity $\mu=|\alpha|^2$ but opposite phases, i.e.
\begin{equation}
    \ket{\psi_0}=\ket{\alpha}
    \qquad \text{and} \qquad
    \ket{\psi_1}=\ket{-\alpha},
\end{equation}
with overlap $
    \delta = \abs{\braket{\alpha}{-\alpha}}=\exp(-2\mu)$.

Bob measures the $X=\frac{a+a^\dagger}{\sqrt2}$ quadrature of the incoming state, using homodyne detection. The continuous outcome of the homodyne measurement is binned to a binary output $b\in\{0,1\}$,  determined by the sign of the observed quadrature \footnote{This strategy resembles the minimum-error discrimination (Helstrom \cite{Helstrom1976}) of the two input states, but is actually different from the optimal measurement.}.

The experimental setup is shown in Fig.~\ref{fig:bpsk_implementation}(a). A distributed-feedback laser operating in continuous-wave mode at a wavelength of $1550\,{\rm nm}$ serves as the local oscillator for homodyne detection. The same source also provides the optical field used for state generation. In the preparation stage, a phase modulator driven by the pseudorandom binary signal $x$ generated by the FPGA at $1\,{\rm GHz}$ encodes the states $\ket{\alpha}$ and $\ket{-\alpha}$. A variable optical attenuator subsequently reduces the intensity of these states to the single-photon level. The prepared signal interferes with the local oscillator at the homodyne detector, and the resulting photocurrent is discriminated by electronics and recorded by the FPGA. Since the input sequence sent to the phase modulator is known, the conditional probabilities $p(b|x)$ can be estimated directly from the recorded data. Measurements were performed for five different mean photon numbers given by $ \mu\in\{0.05,\,0.07,\,0.15,\,0.25,\, 0.35\}$. In each case, Alice's input distribution is chosen to be unbiased, i.e. $p(x=0)=1/2$. The experiment used blocks of size $N=5\times10^7$ points. 

From the experimental data, we obtain the estimated rates, which, as before, are given for the asymptotic case (both for min-entropy and BFF). All values are given in Table~\ref{tab:photon_number_experimental_results}, as well as the entropy bounds for the preparations. We also perform the finite-size GEAT analysis which is done here based on the min-entropy approach. This choice is motivated by the observation that, in the asymptotic case, higher rates are obtained via the min-entropy compared to BFF. We believe this is due to the fact that the BFF approach involves a hierarchy of tests (which we run only to a certain fixed level in practice), whereas the min-entropy approach involves a single SDP optimization. 

Finally, we have again performed some numerical simulations of the experiment. The results are shown in Fig.~\ref{fig:bpsk_implementation}(b). We also observe that the min-entropy approach performs better than BFF, except in the regime of $\alpha$ close to 0.

\section{Conclusion}

We have presented a model for SDI QRNG allowing for source leakage. This enables one to take into account noise and fluctuations originating at the preparation device, which are unavoidable in any practical experiment. After presenting the model and its security analysis, we reported on two experimental implementations in optics, based on on-off keying and binary phase-shift keying setups.

We investigated two different methods for bounding the entropy. The first one aims at bounding the min-entropy, while the second directly bounds the von Neumann entropy (BFF). In the first implementation (on-off keying), we found that the BFF approach outperforms the min-entropy, as typically expected. However, in the second implementation (phase-shift keying), we observed that the min-entropy performs better in practice compared to BFF. This can be understood by the fact that BFF relaxes the problem to a hierarchy of SDPs, which in practice is run only to a fixed level. In contrast, the min-entropy approach, which in principle only provides sub-optimal bounds on the Shannon entropy, involves a single SDP. It would be interesting to investigate this effect further and better understand in which context BFF provides an advantage.

Finally, the SDI model we introduce, allowing one to take into account source leakage, could be further developed and adapted to other applications. In particular, this model could be interesting for SDI quantum key distribution, and we note a very recent proposal exploring a related direction \cite{mishra2026}.

\section{Acknowledgements}

We thank Boris Korzh and Hugo Zbinden for discussions. The authors acknowledge financial support from the Swiss State Secretariat for Education, Research and Innovation (SERI) under contract numbers UeM019-3 and UeM029-7. This work was also funded with a grant from the Foundation for the University of Geneva (FUNIGE). D. R. acknowledges the Ramón y Cajal Grant RYC2024-050943-I, funded by MICIU/AEI/10.13039/501100011033 and by the European Social Fund Plus (ESF+), the European Union through the Connecting Europe Facility (CEF Digital) programme under the project Iberian Quantum Communication Infrastructure (IberianQCI, Grant Agreement No. 101249593), and through the Interreg VI-A Spain–Portugal (POCTEP) 2021–2027 programme under the project $QUANTUM\_IBER\_IA$ (Project No. $0590\_QUANTUM\_IBER\_IA\_6\_E$).

\bibliographystyle{unsrt}
\bibliography{references.bib}


\newpage
\onecolumngrid
\appendix
\begin{center}
    \Large\bfseries Appendix
\end{center}

\renewcommand{\tocname}{Table of Contents}
\appendixtableofcontents
\setlength{\columnwidth}{\textwidth}

\section{Security model for mixed sources}
\label{app:security_mixed_states}

In this section we present the security model, sketched in the main text, in full detail. The main novelty of our model, with respect to previous overlap-based QRNG protocols~\cite{Brask2017,Roch2025}, is to relax the assumption that the states sent by Alice to Bob are pure. Here, we thus consider sources that may prepare mixed states with bounded fidelity 
\begin{equation}\label{eqapp: F bound}
F(\rho_0,\rho_1)\geq \delta,
\end{equation}
and we want to ensure that the mixedness of these states (due to e.g.\ temperature fluctuations, intensity fluctuations, phase drift, mode mismatch, etc.) is not counted in the truly quantum randomness produced by Bob's measurement. As we shall see, in our model the source mixedness can be equivalently viewed as a side-channel leaking information about the prepared quantum system to an eavesdropper.

\subsection{Bounding source mixedness is necessary}
\label{app:attack}

To start, we now show that in such a mixed-source model, quantum randomness can only be generated if additional assumptions are made on the source. To do so, consider an ideal implementation in which the system $Q$ is prepared in pure states $|\braket{\Psi_0}{\Psi_1}|\geq \delta$ and sent by Alice to Bob, who probes it with the measurement $\{M_b\}_b$. Assume that the produced correlations $p(b|x) = \bra{\Psi_x} M_b \ket{\Psi_x}$ are shown to feature quantum randomness. 

Let us now relax the purity assumption, only retaining the fidelity bound $F(\rho_0,\rho_1) \geq \delta$, and present an alternative instructive realization of the setup leading to the same correlations $p(b|x)$, but without any quantum randomness. We now denote the transmitted system with $C$. Consider the following realization
\begin{equation}
\rho_x=\sum_{b'} p(b'|x) \ketbra{b'}_C \qquad \text{with} \qquad \{\tilde M_b = \ketbra{b}\}_b,
\end{equation}
which satisfies the fidelity assumptions $F(\rho_0,\rho_1) \geq \delta$, since the states $\rho_x$ can be prepared from $\Psi_x$ by a common measurement channel  and the fidelity is monotonic. It is immediate to see that the new realization leads to the same correlations $\Tr [\rho_x \tilde M_b] = p(b|x)$. However, it is also clear that it features no quantum randomness. Indeed, the measurement output $b$ is determined by the classical label $C$, whose mixedness could be e.g.~due to classical noise inside the source, or even controlled by an adversary holding a copy $S$ of $C$.\\

This is not surprising: in this example, all the entropy revealed by Bob's measurement is already present at the source.

\subsection{Source model and purification picture}
\label{app:source_model_purification}

\begin{figure}[t]
\centering
\includegraphics[width=0.35\linewidth]{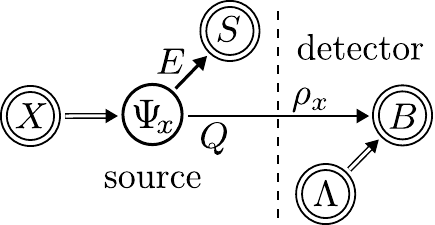}
\caption{
The dependence graph and system labels used in the security models. Full lines represent quantum systems, double lines represent classical registers.
}
\label{fig:Sec_model}
\end{figure}

The previous section shows that on top of the fidelity bound ~\eqref{eqapp: F bound}, an additional assumption on the source is required to hope to certify that Bob's output features quantum randomness (without assuming a model of his detector). Intuitively, we want to guarantee that the states produced by the source are not too mixed. Let us make this intuition precise.

Let $Q$ denote the system sent by Alice to Bob. Our goal is to ensure that classical fluctuations of the source preparing $Q$ are not mistaken for output randomness. We thus introduce an auxiliary classical register $S$  (see Fig.~\ref{fig:Sec_model}), which is not sent to Bob, but controls source fluctuations. The joint state of $SQ$ reads
\begin{equation}
\rho^{(x)}_{SQ}
=
\sum_\mu p(\mu|x)\,[\mu]_S \otimes \Psi^{(x,\mu)}_Q
\qquad \text{with} \qquad
\rho_x=\Tr_S[\rho^{(x)}_{SQ}]=\sum_\mu p(\mu|x)\,\Psi^{(x,\mu)}_Q,
\label{eq:source_cq_app}
\end{equation}
where $[\mu]_S:=\ketbra{\mu}_S$ denotes the states of the classical register. In words, the register $S$ contains the classical label of some (unknown) ensemble decomposition of $\rho_x$. Remark that in this model the source may leak the input $x$ into the auxiliary system $S$ (if $p(\mu|0)p(\mu|1)=0$), which can be the case for practical devices. In turn, for each $x$, we want to bound the leaked information that $S$ has on the system $Q$. This can be done via their mutual information $I(Q:S)_{\rho_{QS}^{(x)}}$, which is precisely equal to the entropy of the marginal state $\rho_x$ of $Q$
\begin{align}\label{eq: I(Q:S)}
I(Q:S)_{\rho_{QS}^{(x)}} = H(Q)_{\rho_{QS}^{(x)}}-H(Q|S)_{\rho_{QS}^{(x)}} = H(Q)_{\rho_{QS}^{(x)}} = H(\rho_x),
\end{align}
where the first equality is the definition of the mutual information, and the second equality is due to the states $\Psi^{(x,\mu)}_Q$ being pure ($H(Q|S)_{\rho_{QS}^{(x)}}=0$). We are now ready to introduce the additional assumption on the source. Concretely, for a fixed $p(x)$ chosen by Alice we require
\begin{align}
   I(Q:S|X)= \sum_x p(x)  \, I(Q:S)_{\rho_{QS}^{(x)}} = \sum_x p(x)   H(\rho_x) \leq h_{\rm src}
\end{align}
Eq.~\eqref{eq: I(Q:S)} demonstrates that this bound can be equivalently understood to limit the source mixedness or the information on the state preparation that leaked into the system $S$.\\
 
Next we discuss how this bound will be used in the security proof. To do so, forget the ensemble decompositions 
$\rho_{SQ}^{(x)}$ of $\rho_x$, and instead consider their purifications on a purifying quantum system $E$
\begin{equation}
\ket{\Psi_x}_{QE}, \qquad \text{with} \qquad \Tr_E[\Psi_x ] = \rho_x \quad.
\end{equation}
By Uhlmann's theorem~\cite{uhlmann1976transition}, the two purifications can be chosen to satisfy $|\braket{\Psi_0}{\Psi_1}| = F(\rho_0,\rho_1)\geq \delta$. Finally, notice that for all $x$ every pure-state ensemble decomposition of $\rho_x$
can be obtained from $\ket{\Psi_x}_{QE}$ by some POVM $\{M_{\mu|x}\}_\mu$ acting on the purifying system $E$. Therefore,
\begin{align}\label{eq:hjw_app}
    \rho^{(x)}_{SQ} = \sum_\mu [\mu]_S\otimes \Tr_E [\Psi_x \left( \id_Q \otimes M_{\mu|x}\right)]  \qquad \text{and} \qquad p(\mu|x) \, \Psi^{(x,\mu)}_Q = \Tr_E [\Psi_x \left( \id_Q \otimes M_{\mu|x}\right)].
\end{align}

Remark that this measurement on $E$ in general depends on the classical input $x$ of the source, as we allowed the system $S$ to contain leaked information on the input. Nevertheless, we have established that the state of the systems $QXS$ after the source reads
\begin{align}
    \rho_{QXS}
    =
    \sum_{x,\mu} p(x)\,
    \Tr_E\!\left[
        \Psi_x\left(\id_Q\otimes M_{\mu|x}\right)
    \right]
    \otimes [x,\mu]_{XS}, \quad \text{with} \quad |\braket{\Psi_0}{\Psi_1}| \geq \delta \quad \text{and} \quad  I(Q:S)_{\rho_{QS}^{(x)}} \leq h_{\rm src}. 
\end{align}

\subsection{Detector model and output randomness}

In our security model the measurement of the system $Q$ is treated as a black box, controlled by a classical hidden variable $\lambda$ stored in the auxiliary register $\Lambda$ (see Fig.~\ref{fig:Sec_model}), initially in the state $\sum_\lambda p(\lambda)[\lambda]_\Lambda$. This register is introduced in order to be able to distinguish the quantum randomness produced by measurement from classical fluctuations within the detector. Crucially, we assume that the source and the detector are only causally related via the system $Q$, so in particular the systems $XS$ and $\Lambda$ are independent. Conditioned on $\lambda$, the detector applies a POVM $\{B_{b|\lambda}\}_{b\in \mathcal B}$ on the system $Q$, where $\mathcal B$ denotes the finite output alphabet. Both experimental implementations use binary outputs
$\mathcal B=\{0,1\}$, but we keep the analysis general.

The measurement result $b$ is stored in the classical register $B$, and the final classical state of all the systems after the measurement reads
\begin{align}
\rho_{BX\Lambda S} &= \sum_{b,x,\lambda} p(x) p(\lambda) \Tr_Q [\rho_{QS}^{(x)} \big( B_{b|\lambda}\otimes \id_S\big)] \otimes [b]_B\otimes [x,\lambda]_{X\Lambda}
\\
&=
\sum_{b,x,\lambda,\mu} p(x)\,p(\lambda)\,
\Tr_{QE}\!\Big[\Psi_x\big(B_{b|\lambda}\otimes M_{\mu|x}\big)\Big]\;
[b]_{B}\otimes [x,\lambda,\mu]_{X,\Lambda,S}.
\label{eq:final_state_app}
\end{align}
We aim to certify the randomness in $B$ against an adversary that holds the registers $X\Lambda S$; to do so, we will lower bound the
conditional von Neumann entropy
\begin{equation}
H(B|X\Lambda S)_{\rho}.
\end{equation}

Interestingly, note that when the register $S$ is discarded the state of the remaining systems $\rho_{BX\Lambda}
=\Tr_S[\rho_{BX\Lambda S}]$ reads 
\begin{align}
\rho_{BX\Lambda} 
&=
\sum_{b,x,\lambda} p(x)\,p(\lambda)\,
\Tr\!\Big[\Psi_x\big(B_{b|\lambda}\otimes \id_{E}\big)\Big]\;
[b]_{B}\otimes [x,\lambda]_{X,\Lambda}
\nonumber\\
&=
\sum_{b,x,\lambda} p(x)\,p(\lambda)\,
\Tr\!\Big[\Psi_x\,\tilde B_{b|\lambda}\Big]\;
[b]_{B}\otimes [x,\lambda]_{X,\Lambda}
\label{eq:state_without_S_app}
\end{align}
where we used $\sum_\mu M_{\mu|x}=\id_{E}$ and introduced the extended black-box POVM $ \tilde B_{b|\lambda}=B_{b|\lambda}\otimes \id_{E}$ acting on the systems $QE$ prepared in the pure states
$\ket{\Psi_x}_{QE}$. Without loss of generality, the entropy $
H(B|X\Lambda)_\rho$
can thus be bounded by assuming that the measurements are performed on pure states $\Psi_x$ that satisfy the overlap bound $|\braket{\Psi_0}{\Psi_1}| = F(\rho_0,\rho_1)\geq \delta$ by construction. To certify our quantity of interest we thus write 
\begin{equation}
H(B|X\Lambda S)_{\rho} = \underbrace{H(B|X\Lambda)_\rho}_{\text{Sec}.~\ref{app:pure_state_entropy_bound}} - \underbrace{(H(B|X\Lambda)_\rho-H(B|X\Lambda S)_{\rho})}_{\text{Sec.}~\ref{app:upgrade}},
\end{equation}
and bound both terms independently in the following sections.

\subsection{Source-entropy subtraction}
\label{app:upgrade}

We now upper-bound the difference 
\begin{align}
  I(B:S|X \Lambda) &=  H(B|X\Lambda)_\rho-H(B|S X \Lambda)_{\rho} 
    \\&= \sum_{x,\lambda} p(x) p(\lambda) \left( H(\rho_{B}^{(x,\lambda)})- H(\rho_{BS}^{(x,\lambda)}) \right)\\
    &=\sum_{x,\lambda} p(x) p(\lambda)\, I(B:S)_{\rho_{BS}^{(x,\lambda)}},\label{eq: ent diff}
\end{align}
where we introduced the classical states $\rho_{BS}^{(x,\lambda)}
:=
\sum_{b,\mu}\Tr\!\Big[\Psi_x\big(B_{b|\lambda}\otimes M_{\mu|x}\big)\Big]\;[b]_B\otimes[\mu]_S$ and $\rho_{B}^{(x,\lambda)} =\Tr_S[\rho_{BS}^{(x,\lambda)}]$. The mutual information in the last line can be written via the relative entropy
\begin{align}
I(B:S)_{\rho_{BS}^{(x,\lambda)}}= D\Big(\rho_{BS}^{(x,\lambda)}\ \Big\|\ \rho_{B}^{(x,\lambda)}\otimes\rho_S^{(x,\lambda)}\Big) 
=D\Big(\rho_{BS}^{(x,\lambda)}\ \Big\|\ \rho_{B}^{(x,\lambda)}\otimes\rho_S^{(x)}\Big),
\end{align}
where we used the fact that $S$ is independent of $\Lambda$ (or algebraically $\sum_b B_{b|\lambda} = \id_Q$). Finally, note that for each $\lambda$ the register $B$ is produced from $Q$ by a measurement channel; monotonicity of the quantum relative entropy thus implies
\begin{align}
D\Big(\rho_{BS}^{(x,\lambda)}\ \Big\|\ \rho_{B}^{(x,\lambda)}\otimes\rho_S^{(x)}\Big) \leq 
 D\Big(\rho_{QS}^{(x)}\ \Big\|\ \rho_{Q}^{(x)}\otimes\rho_S^{(x)}\Big) = I(Q:S)_{\rho_{QS}^{(x)}} = H(\rho_x),
\end{align}
which is exactly the quantity we bounded in the source model. Plugging back into Eq.~\eqref{eq: ent diff}, we summarize the above derivation in the following proposition. 

\begin{proposition}[Randomness bound for mixed states]
For the mixed-source model described above the following bound holds
\begin{equation}
H(B|X \Lambda S)_\rho \ \ge\ H(B|X \Lambda)_\rho \ -\ \sum_x p(x)\,H(\rho_x).
\label{eq:mixedness_subtraction_app}
\end{equation}
\end{proposition}

\subsection{Bounding $H(B|X,\Lambda)$ in the effective pure-state model}
\label{app:pure_state_entropy_bound}

The remaining task is thus to lower-bound the entropy 
\begin{align}
H(B|X \Lambda)_\rho, \qquad \text{with} \qquad 
\rho_{BX\Lambda}
=
\sum_{b,x,\lambda} p(x)\,p(\lambda)\,
\Tr\!\Big[\Psi_x\,\tilde B_{b|\lambda}\Big]\;
[b]_{B}\otimes [x,\lambda]_{X,\Lambda} \qquad \text{and}\qquad  \abs{\braket{\Psi_0}{\Psi_1}}= \delta.
\end{align}
 corresponding to the worst case compatible with \(F(\rho_0,\rho_1)\geq\delta\). Notice that although we didn't impose a bound on the Hilbert space dimension supporting $\rho_0$ and $\rho_1$,  the pure states $\ket{\Psi_0}$ and $\ket{\Psi_1}$ always span a two-dimensional Hilbert space and the measurements $\{\tilde B_{b|\lambda}\}$ are qubit POVMs. In particular, we can always choose a basis fixing \begin{equation}
\ket{\Psi_0}=\ket{0}\qquad  \text{and} \qquad \ket{\Psi_1}=\delta \ket{0}+ \sqrt{1-\delta^2} \ket{1}
\end{equation}
In addition, the entropy $H(B|X \Lambda)_\rho$ is constrained by the statistics $p(b|x) =\sum_\lambda p(\lambda) \Tr\!\Big[\Psi_x\,\tilde B_{b|\lambda}\Big]$ observed in the experiment. Hence, the full optimization problem that we wish to solve reads
\begin{align}\label{eq: opt 1}
    \min_{p(\lambda), \text{ POVMs } \{ \tilde B_{b|\lambda}\}} \qquad &H(B|X \Lambda)_\rho \\
    \nonumber
     \text{with} \qquad& \rho_{BX\Lambda} = \sum_{\lambda,x,b} p(x) p(\lambda) q(b|x,\lambda)\, [b,x,\lambda]_{BX\Lambda} \quad \text{and}  \quad q(b|x,\lambda) =
    \Tr[\Psi_x\widetilde B_{b|\lambda}]\\
    \text{subject to} \qquad &p(b|x) =\sum_\lambda p(\lambda) q(b|x,\lambda).\nonumber
\end{align}
Here, the goal function $H(B|X\Lambda)_\rho
    =
    -\sum_{x,\lambda,b}
    p(x)p(\lambda)\,
    q(b|x,\lambda)\log_2 q(b|x,\lambda)$ depends explicitly on the optimization variable $p(\lambda)$, while the observed statistics only constrain the averages $\sum_\lambda p(\lambda)q(b|x,\lambda)=p(b|x)$.

Remark that although the optimization variable is an ensemble of qubit POVMs $\{p(\lambda), \{\tilde B_{b|\lambda}\}_b\}_\lambda$, the above minimization is not an SDP:
the objective is nonlinear, and the variable $\lambda$ may take arbitrarily many,
possibly continuous, values. We address these difficulties using two complementary
methods. Appendix~\ref{app:hmin_app} groups strategies into finitely many guessing patterns and absorbs their probabilities into subnormalized POVM elements. This yields an SDP for the worst-case guessing probability and hence a lower bound on the conditional min-entropy, which in turn lower-bounds $H(B|X\Lambda)$. Appendix~\ref{app:bff_app} combines the BFF method \cite{BFF} with an operator lifting to obtain finite-dimensional
SDP relaxations that directly lower-bound
the conditional von Neumann entropy.

\section{Min-entropy for a classical adversary}
\label{app:hmin_app}

\subsection{Primal SDP}

In this section, we derive a semidefinite program (SDP) to compute a lower bound on the conditional min-entropy
$H_{\min}(B|X,\Lambda)$ against a \emph{classical} adversary holding the side-information register $\Lambda$ that controls
the measurement device. Throughout this section, $x\in\{0,1\}$ and
$\mathcal B$ is a finite output alphabet. Both experimental implementations use
$\mathcal B=\{0,1\}$; the same formulation also allows
$\mathcal B=\{0,1,\varnothing\}$, where $\varnothing$
denotes an inconclusive outcome.

Recall that the min-entropy is defined through the optimal guessing probability,
\begin{equation}
    H_{\min}(B|X,\Lambda)=-\log_2 p_{\mathrm{guess}}(B|X,\Lambda),
\end{equation}
where
\begin{equation}
    p_{\mathrm{guess}}(B|X,\Lambda)
    =
    \sum_{x}p(x)\sum_{\lambda}p(\lambda)\,
    \max_{b\in\mathcal{B}} \Tr\!\left[\rho_x\,B_{b|\lambda}\right].
    \label{eq:pg_def_app}
\end{equation}
Here $\rho_x=\ket{\psi_x}\!\bra{\psi_x}$ are the (effective) two pure qubit states $\ket{\psi_0}=\ket{0}, \ 
    \ket{\psi_1}=\delta\,\ket{0}+\sqrt{1-\delta^2}\,\ket{1},$
and $\{B_{b|\lambda}\}_{b\in\mathcal{B}}$ is the POVM applied by the device when its internal classical variable is $\lambda$. The expression \eqref{eq:pg_def_app} involves an \emph{a priori} unbounded number of strategies $\lambda$. 

Following a standard reduction (see, e.g., the derivation in the USD-based SDI-QRNG analysis of
\cite{Brask2017}), one can group together all strategies that lead to the same maximizer $b$ for each input $x$. Each strategy is assigned a guessing pattern
$(\lambda_0,\lambda_1)\in\mathcal B^2$, where
$\lambda_x$ is a most likely outcome for input $x$. Strategies with the same pattern can be grouped
together. There are $|\mathcal B|^2$ patterns: four for binary outputs and nine for three outputs. We absorb the (unknown) weights $p(\lambda)$ into subnormalized POVM elements by defining
\begin{equation}
    M_b^{\lambda_0,\lambda_1} := p(\lambda_0,\lambda_1)\,B_{b|\lambda_0,\lambda_1},
\end{equation}
so that $M_b^{\lambda_0,\lambda_1}\succeq 0$ and
\begin{equation}
    \sum_{b\in\mathcal{B}} M_b^{\lambda_0,\lambda_1}=p(\lambda_0,\lambda_1)\,\id.
\end{equation}
On the effective two-dimensional space, the constraint
``proportional to identity'' can be enforced linearly as
\begin{equation}
    \sum_{b\in\mathcal{B}} M_b^{\lambda_0,\lambda_1}
    =
    \frac12\,\Tr\!\left[\sum_{b\in\mathcal{B}} M_b^{\lambda_0,\lambda_1}\right]\id,
    \qquad \forall(\lambda_0,\lambda_1)\in\mathcal{B}^2.
    \label{eq:propto_id_qubit_app}
\end{equation}
Moreover, reproducing the observed statistics amounts to
\begin{equation}
    p(b|x)=\sum_{\lambda_0,\lambda_1\in\mathcal{B}} \Tr\!\left[\rho_x\,M_b^{\lambda_0,\lambda_1}\right],
    \qquad \forall b\in\mathcal{B},\ \forall x\in\{0,1\}.
    \label{eq:stats_constraint_hmin}
\end{equation}

Following these equations, maximizing over all compatible strategies gives the following SDP for the worst-case guessing
probability:

\begin{align}
    p_{\mathrm{guess}}(B|X,\Lambda)
    =
    \max_{\{M_b^{\lambda_0,\lambda_1}\succeq 0\}}
    &\;
    \sum_{x\in\{0,1\}} p(x)
    \sum_{\lambda_0,\lambda_1\in\mathcal{B}}
    \Tr\!\left[\rho_x\,M_{\lambda_x}^{\lambda_0,\lambda_1}\right]
    \label{eq:pg_primal_sdp_lambda01}
    \\
    \text{s.t.}\quad
    &
    \eqref{eq:stats_constraint_hmin},
    \qquad
    \eqref{eq:propto_id_qubit_app}.
    \nonumber
\end{align}

The optimum is the maximum guessing probability
compatible with the conditional probabilities and
the effective source states, hence providing a lower bound on the min-entropy.

\subsection{Dual SDP}
\label{app:hmin_dual}

For finite-size analyses, it is convenient to work with a dual formulation, as every dual-feasible
point gives a linear upper bound on the guessing
probability as a function of the conditional
probabilities $p(b|x)$. These probabilities are
estimated experimentally by the frequencies $\mathrm{freq}(b|x)$; their finite-statistics treatment
is discussed in Appendix~\ref{app:finite_size}. A dual derivation for the USD-based SDI-QRNG guessing
probability can be found in
\cite{Brask2017};
we state here a convenient final form.

Introduce scalar dual variables $\nu_{b,x}\in\mathbb{R}$ for the linear constraints \eqref{eq:stats_constraint_hmin}, and
Hermitian dual variables $H^{\lambda_0,\lambda_1}=H^{\lambda_0,\lambda_1\dagger}$ for the proportional-to-identity
constraints \eqref{eq:propto_id_qubit_app}. Then a valid dual SDP is
\begin{align}
    p_{\mathrm{guess}}(B|X,\Lambda)
    \le
    \min_{\{\nu_{b,x}\},\{H^{\lambda_0,\lambda_1}\}}
    &\;
    \sum_{b\in\mathcal{B}}\sum_{x\in\{0,1\}} \nu_{b,x}\,p(b|x)
    \label{eq:pg_dual_sdp_lambda01}
    \\
    \text{s.t.}\quad\quad
    & H^{\lambda_0,\lambda_1}=(H^{\lambda_0,\lambda_1})^\dagger\\
    &\sum_{x\in\{0,1\}} \Big(p(x)\,\delta_{b,\lambda_x}-\nu_{b,x} \Big)\,\rho_x
    + H^{\lambda_0,\lambda_1}
    -\frac12\,\Tr\!\left[H^{\lambda_0,\lambda_1}\right]\id
    \;\preceq\; 0 
    \nonumber\\[-0.2em]
    &\hspace{7.2cm}
    \forall(\lambda_0,\lambda_1)\in\mathcal{B}^2,\ \forall b\in\mathcal{B}.
    \label{eq:pg_dual_constraints_lambda01}
\end{align}

Any feasible choice of $(\nu_{b,x},H^{\lambda_0,\lambda_1})$ provides a rigorous linear upper bound 
$p_{\mathrm{guess}}(B|X,\Lambda) \leq \sum_{b,x}\nu_{b,x}\,p(b|x)$ on  the guessing probability 
and therefore a lower bound on $H_{\min}(B|X,\Lambda)$ via
$H_{\min}= -\log_2 p_{\mathrm{guess}}$. More precisely, using the concavity of the log function, for $u,w>0$ we have:
\begin{equation}
    -\log_2(u) \geq -\log_2(w) - \log_2'(w) (u-w)= - \log_2(w)+ \frac{w-u}{w \ln 2 },
\end{equation}
which allows us to obtain a lower bound on the single-round entropy that is affine in the probabilities
\begin{equation}\label{eq: affinie Hmin}
    H(B|X,\Lambda)\geq  H_{\rm min}(B|X,\Lambda) \geq - \log_2 \left( \sum_{b,x} \nu_{b,x}\,p(b|x)\right)\geq \frac{w-\sum_{b,x} \nu_{b,x}\,p(b|x)}{w \ln(2)} -\log_2{w}.
\end{equation}

This bound holds for every $w>0$, and assumes a fixed $p(x)$ chosen by Alice. In practice, one may choose $w= \sum_{b,x} \nu_{b,x}\,{\rm freq}(b|x)$, where ${\rm freq}(b|x)$ denotes frequencies estimated from a separate preliminary
data block, giving the (asymptotically) tightest bound. Together with the source-entropy subtraction, the affine bound in Eq.~\eqref{eq: affinie Hmin} is used to construct a min-tradeoff function for the GEAT~\cite{geat}, yielding a finite-size bound on the smooth min-entropy of Bob's output string. See Appendix~\ref{app:finite_size} for details.

\section{Von Neumann entropy via BFF}
\label{app:bff_app}

The min-entropy bound can be conservative. Therefore, one may want to obtain a tighter bound by computing a bound on the von Neumann entropy directly. We develop such a bound here using the method of Brown--Fawzi--Fawzi (BFF) \cite{BFF}. For a bipartite state $\omega_{BE}$ the conditional von Neumann entropy can be written as
\begin{equation}
H(B|E)_\omega = -D\!\left(\omega_{BE}\,\middle\|\, \id_B\otimes \omega_E\right),
\label{eq:cond_entropy_relent_app}
\end{equation}
where $D(\rho\|\sigma)=\Tr[\rho(\logtwo \rho-\logtwo\sigma)]$ is the quantum relative entropy.
This identity is convenient because BFF provides an efficiently computable upper bound on $D(\rho\|\sigma)$, hence a lower
bound on $H(B|E)$.

\subsection{BFF bound on the relative entropy}

We use Theorem~2.1 from Ref.~\cite{BFF}.

\begin{theorem}[BFF, Theorem 2.1 \cite{BFF}]
\label{thm:BFF_app}
Let $\rho,\sigma\succeq 0$ on a finite-dimensional Hilbert space and assume $\rho\le \lambda \sigma$ for some $\lambda>0$.
Then for any $m\in\mathbb{N}$ there exist nodes $t_1,\dots,t_m\in(0,1]$ and weights $w_1,\dots,w_m>0$ such that

\begin{align}
D(\rho\|\sigma)
\le
-c_m
-\sum_{i=1}^{m-1}\frac{w_i}{t_i\ln 2}\;
\inf_{\substack{Z_i\\ \|Z_i\|\le \alpha_i}}
\Big(
\Tr[\rho\,(Z_i+Z_i^\dagger+(1-t_i)Z_i^\dagger Z_i)]
+ t_i\,\Tr[\sigma\,Z_i Z_i^\dagger]
\Big),
\label{eq:bff_thm_app}
\end{align}
where $\|\cdot\|$ is the operator norm,  $\alpha_i=\frac{3}{2}\max\{1/t_i,\lambda/(1-t_i)\}$ and
\begin{equation}
c_m := \Tr[\rho]\Big(\sum_{i=1}^{m}\frac{w_i}{t_i\ln 2}-\frac{\lambda}{m^2\ln 2}\Big).
\end{equation}
Moreover, the right-hand side converges to $D(\rho\|\sigma)$ as $m\to\infty$. 
\end{theorem}

The scalars $\{t_i\}_{i=1}^m$ and $\{w_i\}_{i=1}^m$ appearing in Theorem~\ref{thm:BFF_app} are the nodes and weights of a
Gauss--Radau quadrature rule on $[0,1]$ with prescribed endpoint $t_m=1$ and endpoint weight $w_m=1/m^2$, arising from an integral representation of the logarithm. Consequently, for fixed $\lambda$ (and $\Tr[\rho]=1$) these coefficients---and hence $c_m$---are explicit
constants determined solely by the chosen quadrature. The theorem therefore yields a \emph{hierarchy} of efficiently
computable upper bounds on $D(\rho\|\sigma)$: for each $m$ one solves $m\!-\!1$ independent minimizations whose objective
is linear in $\rho$ and $\sigma$ and quadratic in the auxiliary operator $Z_i$. As $m$ increases, the underlying rational
approximations form a sequence of lower bounds to $\ln(\cdot)$ that converges pointwise to $\ln(\cdot)$, which implies
that the resulting BFF bounds converge to the true relative entropy; equivalently, the induced entropy lower bounds become
tight in the limit $m\to\infty$.\\

Combining \eqref{eq:cond_entropy_relent_app} with Theorem~\ref{thm:BFF_app} yields a computable lower bound on
$H(B|E)$:
\begin{equation}
H(B|E)_\omega
\ \ge\
c_m+\sum_{i=1}^{m-1}\tau_i\,
\inf_{\|Z_i\|\le \alpha_i}
\Big(
\Tr[\omega_{BE}\,(Z_i+Z_i^\dagger+(1-t_i)Z_i^\dagger Z_i)]
+ t_i\,\Tr[(\id_B\otimes\omega_E)\,Z_i Z_i^\dagger]
\Big),
\label{eq:bff_to_entropy_app}
\end{equation}
where we defined $\tau_i:=\frac{w_i}{t_i\ln 2}$.\\

In our application, $B$ is classical, so we apply the theorem to a classical-quantum (cq) state of the form:
\begin{equation}
\omega_{BE}=\sum_b [b]_B\otimes \omega_E^{(b)},
\qquad
\omega_E=\sum_b \omega_E^{(b)}.
\label{eq:cq_form_app}
\end{equation}
Here $[b]_B=\ketbra{b}_B$, and the operators
$\omega_E^{(b)}$ are sub-normalized, with
$\Tr[\omega_E^{(b)}]=p(b)$.\\

First, notice that for such states it is immediate to see that $\omega_{BE}\le \id_B\otimes \omega_E$, hence we can set $\lambda=1$ in Theorem~\ref{thm:BFF_app}. Using this and $w_m=1/m^2$ gives 
\begin{equation}
    c_m=\sum_{i=1}^{m-1}\tau_i ,\qquad \qquad \tau_i:=\frac{w_i}{t_i\ln 2}
\end{equation}

Next, for cq states, one can restrict the infimum in the theorem to operators $Z$ that are block-diagonal in the classical register $B$. This is the content of the next lemma.
\begin{lemma}
\label{lem:blockdiagZ_app}
Let $\omega_{BE}=\sum_b\ketbra{b}{b}_B\otimes \omega_E^{(b)}$ and $\sigma=\id_B\otimes\omega_E$.
For any operator $Z$ on $B\otimes E$,
$Z=\sum_{i,j}\ketbra{i}{j}_B\otimes Y_{ij}$, define its diagonal part $Z^\Delta:=\sum_b \ketbra{b}{b}_B\otimes Y_{bb}$.
Then for any $t\in(0,1]$
\begin{equation}
\Tr[\omega_{BE}(Z+Z^\dagger+(1-t)Z^\dagger Z)] + t\Tr[\sigma ZZ^\dagger]
\ \ge\
\Tr[\omega_{BE}(Z^\Delta+(Z^\Delta)^\dagger+(1-t)(Z^\Delta)^\dagger Z^\Delta)] + t\Tr[\sigma Z^\Delta(Z^\Delta)^\dagger].
\end{equation}
Therefore the infimum in \eqref{eq:bff_to_entropy_app} can be restricted to block-diagonal $Z=\sum_b \ketbra{b}{b}_B\otimes Z_b$ without loss of generality.\\
\end{lemma}

\begin{proof}
Since $\omega_{BE}$ is block-diagonal on $B$, we have
\begin{align}
\Tr[\omega_{BE}(Z+Z^\dagger)]
&=\sum_b \Tr\!\big[\omega_E^{(b)}(Y_{bb}+Y_{bb}^\dagger)\big]
=\Tr[\omega_{BE}(Z^\Delta+(Z^\Delta)^\dagger)].
\end{align}

For the quadratic terms, note that
\(
Z^\dagger Z=\sum_{i,j}\ketbra{i}{j}\otimes \sum_k Y_{ki}^\dagger Y_{kj}
\),
hence
\begin{align}
\Tr[\omega_{BE}Z^\dagger Z]
&= \sum_b\Tr[\omega_E^{(b)} (Z^\dagger Z)_{b b}]=
\sum_b \Tr\!\Big[ \omega_E^{(b)} \sum_k Y_{kb}^\dagger Y_{kb} \Big]
\ \ge\
\sum_b \Tr[\omega_E^{(b)}Y_{bb}^\dagger Y_{bb}]
=\Tr[\omega_{BE}(Z^\Delta)^\dagger Z^\Delta],
\\
\Tr[\sigma ZZ^\dagger]
&= \sum_b \Tr\!\Big[\omega_E (ZZ^\dagger)_{bb}\Big] =
\sum_b \Tr\!\Big[\omega_E\sum_{k}Y_{bk}Y_{bk}^\dagger\Big]
\ \ge\
\sum_b \Tr\!\Big[\omega_E Y_{bb}Y_{bb}^\dagger\Big]
=\Tr[\sigma Z^\Delta(Z^\Delta)^\dagger],
\end{align}
since each term $Y_{kb}^\dagger Y_{kb}$ and $Y_{bk}Y_{bk}^\dagger$ is positive semi-definite. Moreover, $\|Z^\Delta\|\leq\|Z\|$, thus the replacement also preserves the norm constraint.
\end{proof}

Thus, for cq states, BFF reduces to an optimization over operators $Z_i^{b}$ acting only on Eve's system $E$:
\begin{equation}
Z_i=\sum_b \ketbra{b}_B\otimes Z_i^{b}.
\end{equation}

\subsection{Conditional states for a classical adversary}
We now take $E=\Lambda$, as classical side information and $X$ as an independent public classical input register. After Bob's measurement, the joint conditional state on $(B,E)$ given $x$ is classical on both $B$ and $E$ and can be written as
\begin{align}
    \widetilde{\rho}_{BE|x}
    &= \sum_{b\in\cB} \ketbra{b}{b}_B \otimes \widetilde{\sigma}_{E}^{\,b|x},
    \qquad
    \widetilde{\sigma}_{E}^{\,b|x}
    := \sum_{\lambda} p(\lambda)\, \Tr\!\big[B_{b|\lambda}\rho_x\big] \ketbra{\lambda}{\lambda}_E ,
    \label{eq:cq_state_BE_x}
\end{align}
and the averaged state including the classical input register $X$ is
\begin{align}
    \widetilde{\rho}_{XBE}
    = \sum_{x\in\cX} p(x)\,\ketbra{x}{x}_X \otimes \widetilde{\rho}_{BE|x}.
    \label{eq:cq_state_XBE}
\end{align}
The observed data are the conditional probabilities
\begin{equation}
    p(b|x)= \sum_{\lambda} p(\lambda)\,\Tr[B_{b|\lambda}\rho_x].
    \label{eq:obs_stats}
\end{equation}
Here $\rho_x=\ketbra{\Psi_x}$ are the (effective) two pure qubit states $\ket{\Psi_0}=\ket{0}, \ 
    \ket{\Psi_1}=\delta\,\ket{0}+\sqrt{1-\delta^2}\,\ket{1}$, introduced in Appendix~\ref{app:pure_state_entropy_bound}, 
and $\{B_{b|\lambda}\}_{b\in\mathcal{B}}$ is the POVM applied by the device when its internal classical variable is $\lambda$.

\subsection{Semidefinite relaxation (Primal SDP)}
\label{subsec:protocol_sdp_bff}
We adapt the approach of Ref.~\cite{Roch2025} to the present model. From this point onward, we omit the auxiliary norm constraints $\|Z_i^{b|x}\|\leq\alpha_i$. Enlarging the minimization domain preserves the validity of the entropy lower bound; its optional inclusion is discussed in Remark~\ref{app:remark1}. Plugging in the cq states \eqref{eq:cq_state_BE_x} for each input $x$ and averaging over $x$, we get the following bound for $H(B|X,E)=\sum_x p(x)H(B|E)_{\widetilde{\rho}_{BE|x}}$:
\begin{align}
H(B|X,E)_{\widetilde{\rho}}
\ge
c_m
+
\inf_{\{Z_{i}^{b|x}\}}
\sum_{i=1}^{m-1}\tau_i
\sum_{x}p(x)\sum_{b}
\Big(
\Tr\!\big[\widetilde{\sigma}_{E}^{\,b|x}(Z_{i}^{b|x}+(Z_{i}^{b|x})^\dagger+(1-t_i)(Z_{i}^{b|x})^\dagger Z_{i}^{b|x})\big]
+t_i\,\Tr\!\big[\widetilde{\sigma}_{E|x}\,Z_{i}^{b|x}(Z_{i}^{b|x})^\dagger\big]
\Big),
\label{eq:bff_bound_protocol_operator_form}
\end{align}
where $\widetilde{\sigma}_{E|x}:=\sum_b \widetilde{\sigma}_{E}^{\,b|x}$. For a fixed physical realization, the auxiliary operators can be chosen independently for each quadrature index $i$ and input $x$. We therefore combine the separate infima into a single infimum over the full family $\{Z_i^{b|x}\}_{i,b,x}$, without changing the value of the bound.\\

\textbf{Classical-Eve reduction:} in our case, Eve only has access to classical information, so after Bob’s measurement, her state is given by
$\widetilde{\sigma}_{E}^{\,b|x}
    := \sum_{\lambda} p(\lambda)\, \Tr\!\big[B_{b|\lambda}\rho_x\big] \ketbra{\lambda}{\lambda}_E$, which is diagonal in the $\{\ket{\lambda}\}$ basis. Following the same argument as in Lemma~\ref{lem:blockdiagZ_app}, we may further restrict $Z_{i}^{b|x}$ to be diagonal in $\lambda$:
\begin{equation}
    Z_{i}^{b|x} = \sum_{\lambda} z^{b|x,\lambda}_i\,\ketbra{\lambda}{\lambda},
    \qquad
    (Z_{i}^{b|x})^\dagger Z_{i}^{b|x} = Z_i^{b|x}(Z_i^{b|x})^\dagger = \sum_{\lambda} |z^{b|x,\lambda}_i|^2\,\ketbra{\lambda}{\lambda}.
\end{equation}
To write the quadratic terms in a form suitable for the semidefinite lifting below, we introduce real auxiliary variables $\eta_i^{b|x,\lambda}\geq|z_i^{b|x,\lambda}|^2$. The objective is then linear in the auxiliary variables. Since the coefficients of $\eta_i^{b|x,\lambda}$ are nonnegative, this substitution leaves the
infimum unchanged. Thus, the optimization in Eq.~\eqref{eq:bff_bound_protocol_operator_form} becomes a minimization over scalars $\{z,\eta\}$:
\begin{align}
H(B|X,E)_{\widetilde{\rho}}
\ge
c_m
+&
\inf_{\substack{\{z^{b|x,\lambda}_i,\eta^{b|x,\lambda}_i\}\\ \eta^{b|x,\lambda}_i \geq |z^{b|x,\lambda}_i|^2}}
\Bigg\{ \sum_{i=1}^{m-1}\tau_i\;
\sum_{x}p(x)\sum_{b,\lambda} p(\lambda)\\
& \times \left[\Tr[B_{b|\lambda}\rho_x]
\Big(
z^{b|x,\lambda}_i+ (z^{b|x,\lambda}_i)^\ast + (1-t_i)\eta^{b|x,\lambda}_i
\Big)
+
t_i\,\eta^{b|x,\lambda}_i \right]
\Bigg\}.
\nonumber
\end{align}   
Note that only the combinations $z^{b|x,\lambda}_i+ (z^{b|x,\lambda}_i)^\ast = 2 Re(z^{b|x,\lambda}_i)$ appear in the BFF objective,
so one can restrict to \emph{real} scalar parameters $z^{b|x,\lambda}_i\in\mathbb{R}$ without affecting the infimum
(a complex phase cannot improve the minimum).\\

The bound must hold for every compatible distribution $p(\lambda)$ and family of POVMs $\{B_{b|\lambda}\}$. We eliminate this unknown decomposition through a semidefinite relaxation, introducing the following matrices
\begin{align}
M_b &:= \sum_{\lambda} p(\lambda)\,B_{b|\lambda},
\label{eq:def_M_bff_app}
\\
\xi^{a,x}_{i,b} &:= \sum_{\lambda} p(\lambda)\, z^{a|x,\lambda}_i\,B_{b|\lambda},
\label{eq:def_xi_bff_app}
\\
\theta^{a,x}_{i,b} &:= \sum_{\lambda} p(\lambda)\, \eta^{a|x,\lambda}_i\,B_{b|\lambda}.
\label{eq:def_theta_bff_app}
\end{align}

The constraint $\eta^{b|x,\lambda}_i\ge (z^{b|x,\lambda}_i)^2$ is equivalent to the $2\times 2$ positivity condition
\begin{equation}
\begin{pmatrix}
1 & z^{b|x,\lambda}_i\\
z^{b|x,\lambda}_i & \eta^{b|x,\lambda}_i
\end{pmatrix}\succeq 0.
\label{eq:scalar_psd}
\end{equation}
Multiplying \eqref{eq:scalar_psd} by $B_{b|\lambda}\succeq 0$ and summing over $\lambda$ gives the block
positivity constraint
\begin{equation}
G^{a,x}_{i,b}:=
\begin{pmatrix}
M_b & \xi^{a,x}_{i,b}\\
\xi^{a,x}_{i,b} & \theta^{a,x}_{i,b}
\end{pmatrix}
=
\sum_{\lambda} p(\lambda)
\begin{pmatrix}
1 & z^{a|x,\lambda}_i\\
z^{a|x,\lambda}_i & \eta^{a|x,\lambda}_i
\end{pmatrix} \otimes B_{b|\lambda}
\succeq 0.
\label{eq:G_psd}
\end{equation}

Any explicit realization (with hidden variable $\lambda$) automatically satisfies the block-positivity constraint~\eqref{eq:G_psd}. In this sense, it is a \emph{necessary} condition, and it allows us to eliminate $\lambda$ by optimizing directly over the lifted variables $(M,\xi,\theta)$. The converse, however, does not necessarily hold. Therefore, the resulting program is a \emph{semidefinite relaxation} of the original formulation.\\

Finally, we must encode the normalization conditions. The POVM normalization gives
\begin{equation}
\sum_{b\in\mathcal{B}} M_b=\id.
\label{eq:Mb_norm}
\end{equation}
Reproducing the observed statistics becomes
\begin{equation}
\Tr[\rho_x M_b]=p(b|x)\qquad \forall b\in\mathcal{B},\ x\in\{0,1\},
\label{eq:Mb_stats}
\end{equation}
where $\rho_x:=\ketbra{\Psi_x}{\Psi_x}$. The remaining normalization conditions for $\xi$ and $\theta$ follow from $\sum_b B_{b|\lambda}=\id$:
\begin{equation}
\sum_{b\in\mathcal{B}} \xi^{a,x}_{i,b} =
\Big(\sum_{\lambda}p(\lambda) z^{a|x,\lambda}_i\Big)\id,
\qquad
\sum_{b\in\mathcal{B}} \theta^{a,x}_{i,b} =
\Big(\sum_{\lambda}p(\lambda) \eta^{a|x,\lambda}_i\Big)\id.
\end{equation}
On the effective two-dimensional support of $\{\ket{\Psi_0},\ket{\Psi_1}\}$, ``proportional to $\id$'' can be enforced
linearly as
\begin{equation}
\sum_b \xi^{a,x}_{i,b} = \frac12\,\Tr\!\Big[\sum_b \xi^{a,x}_{i,b}\Big]\id,
\qquad
\sum_b \theta^{a,x}_{i,b} = \frac12\,\Tr\!\Big[\sum_b \theta^{a,x}_{i,b}\Big]\id.
\label{eq:xi_theta_norm}
\end{equation}

Putting everything together, for any  $m\in \mathbb{N}$ the BFF method yields the following SDP lower bound on $H(B|X,\Lambda)$:

\begin{align}
H(B|X,\Lambda)
\ \ge\
c_m
+
\min_{\substack{\{M_b\}\\ \{\xi^{a,x}_{i,b},\theta^{a,x}_{i,b}\}}}
\sum_{i=1}^{m-1}\tau_i\;
\;
\sum_{x}p(x)\sum_{a\in\mathcal{B}}
\Tr\!\Big[
\rho_x\Big(
2\,\xi^{a,x}_{i,a}
+(1-t_i)\,\theta^{a,x}_{i,a}
+t_i\sum_{b\in\mathcal{B}} \theta^{a,x}_{i,b}
\Big)
\Big]
\label{eq:BFF_SDP_final}
\end{align}

subject to, for all $i,a,x,b$,
\begin{equation}
G^{a,x}_{i,b}\succeq 0,
\qquad
\sum_b M_b=\id,
\qquad
\Tr[\rho_x M_b]=p(b|x),
\qquad
\text{and}\quad \eqref{eq:xi_theta_norm}.
\end{equation}

\textbf{Computational simplification:}
The variables indexed by $i$ do not couple except through the shared POVM $\{M_b\}$.
For numerical efficiency, one may further relax \eqref{eq:BFF_SDP_final} by allowing $\{M_b\}$ to depend on $i$ (solving
$m-1$ independent SDPs and summing the resulting values), which can only decrease the obtained lower bound and thus
remains a valid certified bound. For simplicity and lighter notation, we remove the index $i$. The entropy bound is
\begin{equation}
H(B|X,\Lambda)\ \ge\ c_m + \sum_{i=1}^{m-1}\tau_i\,\beta^\star(t_i).
\end{equation}

where

\begin{align}
\label{eq:primal_single_node}
\beta^\star(t)
&=
\min_{\{M_b \ , \xi^{a,x}_{b},\theta^{a,x}_{b}\}}
\sum_{x}p(x)\sum_{a\in\mathcal{B}}
\Tr\!\Big[
\rho_x\Big(
2\,\xi^{a,x}_{a}
+(1-t)\,\theta^{a,x}_{a}
+t\sum_{b\in\mathcal{B}} \theta^{a,x}_{b}
\Big)
\Big]
\\
\text{s.t.}\quad
&\quad
\begin{pmatrix}
M_b & \xi^{a,x}_{b}\\
\xi^{a,x}_{b} & \theta^{a,x}_{b}
\end{pmatrix}\succeq 0
\qquad \forall a,b,x,
\nonumber\\
&\quad
\sum_{b\in\mathcal{B}} M_b=\id,\qquad
\Tr[\rho_x M_b]=p(b|x)\ \forall b,x,
\nonumber\\
&\quad
\sum_{b\in\mathcal{B}}\xi^{a ,x}_{b}=\frac12\Tr\!\left[\sum_{b\in\mathcal{B}}\xi^{a,x}_{b}\right]\id,
\qquad
\sum_{b\in\mathcal{B}}\theta^{a ,x}_{b}=\frac12\Tr\!\left[\sum_{b\in\mathcal{B}}\theta^{a,x}_{b}\right]\id
\qquad \forall a,x.
\nonumber
\end{align}

\begin{remark}[Optional BFF norm constraint]
\label{app:remark1}
Note that Theorem~\ref{thm:BFF_app} also includes the constraint
$\|Z_i\|\leq\alpha_i$. In the cq case considered here,
this reduces to the pointwise bounds $|z_i^{a|x,\lambda}|\leq\alpha_i$
and can be incorporated into the scalar formulation as
\begin{equation}
    |z_i^{a|x,\lambda}|^2
    \leq \eta_i^{a|x,\lambda}
    \leq \alpha_i^2.
\end{equation}
By the definitions of the lifted variables, these
bounds imply the additional valid constraint
\begin{equation}
    \theta_{i,b}^{a,x}\preceq\alpha_i^2 M_b
    \qquad \forall\,i,a,x,b.
    \label{eq:bff_optional_norm}
\end{equation}
This additional constraint may strengthen the SDP relaxation, but we do not impose it
in our numerical implementation. In practice, it does not improve the optimal value as the minimizer of the SDP without this constraint already satisfies it. In particular, it is usually inactive, as including it adds semidefinite constraints and may increase the computational cost, while its effect on numerical conditioning depends on the instance and solver. Omitting this constraint enlarges the feasible set and can only decrease the minimization value.
Consequently, the resulting entropy lower bound remains valid (although it may be weaker in general). Finally, positivity of $M_b$ and $\theta_{i,b}^{a,x}$ already follows from imposing $G\succeq0$, since they are diagonal blocks of $G$.
\end{remark}

\subsection{Dual SDP}

We now derive the dual of \eqref{eq:primal_single_node}.
The guiding idea is standard: we form a Lagrangian by adding each constraint multiplied by
a Lagrange multiplier; then we minimize the Lagrangian over the primal variables.
The result is a \emph{dual} maximization whose feasible points provide certified lower bounds.\\

We first introduce the following dual variables / Lagrange multipliers:
\begin{itemize}
\item PSD $4\times4$ block multipliers $R^{a,x}_b\succeq 0$ for the constraints $G^{a,x}_b\succeq 0$,
with block decomposition
\begin{equation}
R^{a,x}_b=
\begin{pmatrix}
A^{a,x}_b & B^{a,x}_b\\
(B^{a,x}_b)^\dagger & C^{a,x}_b
\end{pmatrix}\succeq 0.
\label{eq:R_blocks}
\end{equation}

\item Hermitian $2\times 2$ matrix $\Lambda$ for the completeness constraint $\sum_b M_b=\id$.
\item Real scalars $\nu_{b,x}$ for the constraints $\Tr[\rho_xM_b]=p(b|x)$.

\item Hermitian $2\times 2$ \emph{traceless} matrices $\Gamma^{a,x}$ and $\Delta^{a,x}$ for constraints $\sum_b \xi^{a,x}_b \propto \id$ and $\sum_b \theta^{a,x}_b \propto \id$ (on a qubit) \\

\end{itemize}

Note that, in the primal, the constraints $\sum_b \xi^{a,x}_b \propto \id$ and $\sum_b \theta^{a,x}_b \propto \id$ (on a qubit)
are enforced by requiring that their \emph{traceless} parts vanish, namely
\begin{equation}
\Pi_0\!\left(\sum_{b}\xi^{a,x}_b\right)=0,
\qquad
\Pi_0\!\left(\sum_{b}\theta^{a,x}_b\right)=0,
\qquad
\Pi_0(Y):=Y-\tfrac12\Tr[Y]\id .
\end{equation}

Therefore, the corresponding Lagrange terms can be written explicitly as
\begin{align}
\Tr\!\left[
\Gamma^{a,x}\Big(\sum_b \xi^{a,x}_{b}-\tfrac12\Tr[\sum_b\xi^{a,x}_{b}]\,\id\Big)\right],
\qquad
\Tr\!\left[
\Delta^{a,x}\Big(\sum_b \theta^{a,x}_{b}-\tfrac12\Tr[\sum_b\theta^{a,x}_{b}]\,\id\Big)\right].
\end{align}
Since $\Pi_0$ is the projector onto the traceless subspace, we have
\begin{equation}
\Tr\!\big[X\,\Pi_0(Y)\big]=\Tr\!\big[\Pi_0(X)\,Y\big]\qquad \forall\,X,Y,
\end{equation}

so only the traceless components $\Pi_0(\Gamma^{a,x})$ and $\Pi_0(\Delta^{a,x})$ affect the Lagrangian. Accordingly, we may choose the associated dual multipliers $\Gamma^{a,x}$ and $\Delta^{a,x}$ to be traceless without
loss of generality, with the corresponding Lagrange terms:
\begin{align}
\Tr\!\left[
\Gamma^{a,x}\sum_b \xi^{a,x}_{b}\right],
\qquad
\Tr\!\left[
\Delta^{a,x}\sum_b \theta^{a,x}_{b}\right].
\end{align}

We can then write the Lagrangian as

\begin{align}
\mathcal{L}
&=
\sum_{x} p(x)\sum_{a}
\Tr\!\Big[
\rho_x\big(
2\,\xi^{a,x}_{a}
+(1-t)\,\theta^{a,x}_{a}
+t\sum_{b}\theta^{a,x}_{b}
\big)\Big]
\nonumber\\
&\quad
-\sum_{a,x,b}\Tr\!\big[R^{a,x}_b\,G^{a,x}_b\big]
+\Tr\!\Big[\Lambda\Big(\sum_{b}M_b - \id \Big)\Big]
+\sum_{b,x}\nu_{b,x}\Big(\Tr[\rho_x M_b]- p(b|x) \Big)
\nonumber\\
&\quad
+\sum_{a,x}\Tr\!\Big[\Gamma^{a,x}\sum_{b}\xi^{a,x}_b\Big]
+\sum_{a,x}\Tr\!\Big[\Delta^{a,x}\sum_{b}\theta^{a,x}_b\Big],
\label{eq:lagrangian_clean}
\end{align}

Using the block forms \eqref{eq:G_psd} and \eqref{eq:R_blocks} we have
\begin{equation}
\Tr\!\big[R^{a,x}_b\,G^{a,x}_b\big]
=
\Tr\!\big[A^{a,x}_b M_b\big]
+
\Tr\!\big[B^{a,x}_b \xi^{a,x}_b\big]
+
\Tr\!\big[(B^{a,x}_b)^\dagger \xi^{a,x}_b\big]
+
\Tr\!\big[C^{a,x}_b \theta^{a,x}_b\big].
\label{eq:RG_expand}
\end{equation}

Regrouping all terms that depend on each primal variable, the Lagrangian can be written as
\begin{align}
\mathcal{L}
&=
\sum_{b\in\mathcal{B}}\Tr\!\big[M_b\,F_b\big]
\;+\;
\sum_{a,x,b}\Tr\!\big[\xi^{a,x}_b\,K^{a,x}_b\big]
\;+\;
\sum_{a,x,b}\Tr\!\big[\theta^{a,x}_b\,H^{a,x}_b\big]
\;-\;
\Tr[\Lambda]
\;-\;
\sum_{b,x}\nu_{b,x}\,p(b|x),
\label{eq:lagrangian_collected}
\end{align}
where the coefficient matrices are
\begin{align}
F_b
&:=
\Lambda + \sum_{x}\nu_{b,x}\rho_x
- \sum_{a,x}A^{a,x}_b,
\\
K^{a,x}_b
&:=
2\,p(x)\rho_x\,\delta_{b,a}
+\Gamma^{a,x}
-\Big(B^{a,x}_b + (B^{a,x}_b)^\dagger\Big),
\\
H^{a,x}_b
&:=
p(x)\rho_x\Big((1-t)\delta_{b,a}+t\Big)
+\Delta^{a,x}
-C^{a,x}_b.
\end{align}

The dual function is the infimum of the Lagrangian over the variables of the primal program, i.e. $g=\inf_{M,\xi,\theta}\mathcal{L}$.
This infimum is finite only if the coefficients of the primal variables vanish. Therefore, setting $F_b = K^{a,x}_b = H^{a,x}_b=0$, the Lagrangian reduces to
\begin{equation}
g=- \Tr[\Lambda] -\sum_{b,x}\nu_{b,x}\,p(b|x).
\end{equation}

giving us a lower bound on the optimal solution of the primal semidefinite program. Therefore, to get good bounds, we must maximize $g$ over the
set of dual variables that satisfy $F_b = K^{a,x}_b = H^{a,x}_b=0$. This maximization gives the following dual SDP:

\begin{align}
\beta^\star(t)
=
\max\limits_{\substack{\Lambda,\{\nu_{b,x}\},\{R^{a,x}_b\}\\
\{\Gamma^{a,x}\},\{\Delta^{a,x}\}
}}
&\quad
-\Tr[\Lambda] - \sum_{b,x}\nu_{b,x}\,p(b|x)
\label{eq:dual_single_node}
\\
\text{s.t.}\quad
&\quad
R^{a,x}_b=
\begin{pmatrix}
A^{a,x}_b & B^{a,x}_b\\
(B^{a,x}_b)^\dagger & C^{a,x}_b
\end{pmatrix}\succeq 0,
\qquad
\Tr[\Gamma^{a,x}]=\Tr[\Delta^{a,x}]=0,
\nonumber\\
&\quad
\sum_{a,x} A^{a,x}_b
=
\Lambda + \sum_{x}\nu_{b,x}\rho_x
\qquad \forall b,
\nonumber\\
&\quad
B^{a,x}_b + (B^{a,x}_b)^\dagger
=
2\,p(x)\,\rho_x\,\delta_{b,a}
+\Gamma^{a,x}
\qquad \forall a,x,b,
\nonumber\\
&\quad
C^{a,x}_b
=
p(x)\,\rho_x\big((1-t)\delta_{b,a}+t\big)
+\Delta^{a,x}
\qquad \forall a,x,b.
\nonumber
\end{align}

The entropy bound is
\begin{equation}
\label{eq:dual_sum}
H(B|X,\Lambda)\ \ge\ c_m + \sum_{i=1}^{m-1}\tau_i\,\beta^\star(t_i).
\end{equation}

A key feature of the dual formulation \eqref{eq:dual_single_node} is that the objective depends on the observed data only through the linear functional $\sum_{b,x}\nu_{b,x}p(b|x)$. Thus, once a dual feasible point is found, it immediately yields a valid lower bound for any $p(b|x)$ compatible with the security model. Combining these node-wise bounds gives the affine single-round entropy bound of Eq.~\eqref{eq:dual_sum} used in the GEAT finite-size analysis of Appendix~\ref{app:finite_size}.

\begin{remark}[Optional BFF norm constraint in the dual]
Note that the optional BFF norm constraint discussed in Remark~\ref{app:remark1} can also be included in the dual. At a fixed quadrature node $t = t_i$, adding $\theta_b^{a,x}\preceq\alpha_i^2M_b$ to the primal introduces PSD dual multipliers, $T_b^{a,x}\succeq0$, with the additional Lagrangian term $~ -\sum_{a,x,b}
\Tr\!\left[
T_b^{a,x}
\bigl(\alpha_i^2M_b-\theta_b^{a,x}\bigr)
\right].$
Consequently, the corresponding dual constraints become
\begin{align}
\sum_{a,x}A_b^{a,x}
&=
\Lambda+\sum_x\nu_{b,x}\rho_x
-\alpha_i^2\sum_{a,x}T_b^{a,x},
\\
C_b^{a,x}
&=
p(x)\rho_x\bigl((1-t_i)\delta_{b,a}+t_i\bigr)
+\Delta^{a,x}+T_b^{a,x},
\end{align}
for all relevant indices. The dual objective and the remaining constraints are unchanged. These multipliers may strengthen the entropy bound. We set $T_b^{a,x}=0$, consistent with omitting the optional norm constraint, as discussed in Remark~\ref{app:remark1}.
\end{remark}

\section{Finite-size effects and entropy accumulation}
\label{app:finite_size}

In a real experiment, the joint probabilities $p(b|x)$ are not directly accessible but must be estimated from a
finite number of rounds $N$. Moreover, while we can assume that the inputs $x_i$ are drawn from the fixed distribution $p(x)$, the conditional probability $p_i(b_i|x_i)$ might in general change from round to round. Let $n_{b,x}$ denote the number of rounds where preparation $x$ was used and outcome $b$ was observed. We define the empirical frequencies
\begin{equation}
\mathrm{freq}(b,x):=\frac{n_{b,x}}{N}.
\label{eq:freq_v2}
\end{equation}
As specified below, based on these frequencies observed after $N$ rounds the protocol either accepts or aborts. Upon acceptance, randomness is extracted from the full output string $b^N=b_1\cdots b_N$ by privacy amplification.  Unlike in QKD, where key-generation rounds are interleaved with randomly chosen test rounds, in our protocol every round is used both for randomness generation and for estimating the statistics.\\

To quantify the generated randomness, let $E_N$ denote all the information held by the adversary at the end of the protocol. It is specified below and contains in particular $X^N$, $S^N$ and $\Lambda^N$. The relevant quantity is the conditional smooth min-entropy~\cite{renner}
\begin{equation}
H_{\rm min}^{\epsilon}(B^N|E_N),
\end{equation}
where the smoothing parameter $\epsilon$ is defined with respect to the purified distance. By the leftover hash lemma~\cite[Thm.~6]{tomamichel2011leftover}, hashing $B^N$ to a string $K$ of length
\begin{equation}
\ell\ \le\ H_{\rm min}^{\epsilon}(B^N|E_N)-2\log\frac{1}{\epsilon_{\rm PA}}
\label{eq:ell_v2}
\end{equation}
yields a string that is $(2\epsilon+\epsilon_{\rm PA})$-close to uniform and independent of $E_N$. In other words, a bitstring sufficiently shorter than $H_{\rm min}^{\epsilon}(B^N|E_N)$ is as uniformly random as desired.

Next, let $\Omega$ denote the event that the protocol accepts; it is a set of accepted frequencies ${\rm freq}(b,x)$. The protocol is said to be $\epsilon_{\rm sound}$-\emph{sound} if, for all devices and attacks compatible with the security model,
\begin{equation}
\Pr[\Omega]\cdot\frac12\left\|\rho_{KE_N|\Omega}-\big(\frac{[0]+[1]}{2}\big)^{\otimes \ell}_K\otimes\rho_{E_N|\Omega}\right\|_1\ \le\ \epsilon_{\rm sound}.
\label{eq:soundness_v2}
\end{equation}
The trace distance bounds the probability of distinguishing the real output from an ideal random string of length $\ell$, uncorrelated with and unknown to the adversary, so $\epsilon_{\rm sound}$ can be read as a failure probability. Aborting is always safe, which is why failures are weighted by $\Pr[\Omega]$. The protocol is said to be $\epsilon_{\rm compl}$-\emph{complete} if the honest devices, operating as expected, are accepted with probability at least $1-\epsilon_{\rm compl}$.

\subsection{Generalized entropy accumulation theorem}
\label{app:geat_v2}

The entropy accumulation theorem (EAT)~\cite{eat} and the generalized entropy accumulation theorem (GEAT)~\cite{geat,geat2} are standard modern techniques for lower-bounding the smooth min-entropy accumulated over $N$ rounds in terms of single-round entropies. The GEAT applies directly to the prepare-and-measure scenario considered here. It does \emph{not} rely on the i.i.d.\ assumption; instead, it allows general sequential attacks, which we now describe.\\

\begin{figure}[h!]
    \centering
    \includegraphics[width=0.8\linewidth]{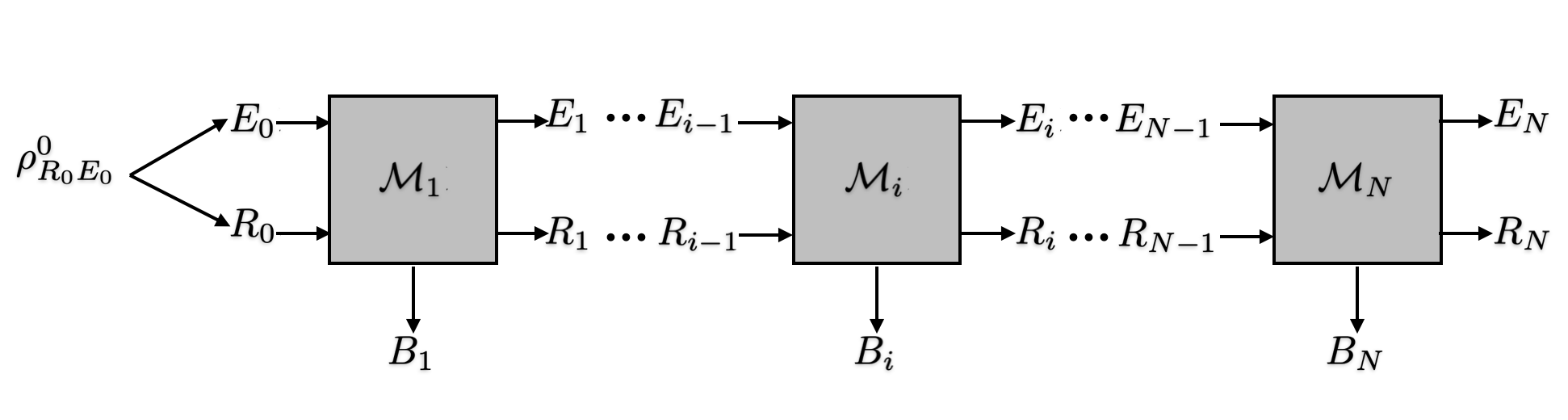}
    \caption{Schematic of the generation of $\rho_{B^NE}$ and of side information in GEAT.}
    \captionsetup{justification=centering}
    \label{fig:GEATscheme}
\end{figure}

\paragraph{Sequential model.}
Let $R_i$ denote the classical internal memory of Bob's measurement device after round $i$. This memory may carry correlations between rounds, e.g.\ past outcomes or effects of dead time, afterpulsing and slow drifts. Let $E_i$ denote Eve's side information after round $i$, and $B_i$ the register holding the classical output of round $i$, whose randomness against Eve we wish to certify. The process starts from some initial state $\rho^0_{R_0E_0}$ and evolves round by round via a sequence of channels
\begin{equation}
\mathcal{M}_i:\ R_{i-1}E_{i-1}\ \longrightarrow\ B_iR_iE_i,
\end{equation}
as illustrated in Fig.~\ref{fig:GEATscheme}. In our security model, Eve's system after round $i$ is
\begin{equation}
E_i = E_{i-1}\,\Lambda_i\,X_i\,S_i,
\label{eq:Ei_v2}
\end{equation}
where $\Lambda_i$ is the detector's hidden variable in round $i$, which Eve may choose adaptively as a function of $E_{i-1}$. $X_i$ is the input. $S_i$ contains the source leakage together with any classical description of the source at that round, including its memory of previous rounds, as long as the bound on $I(Q_i:S_i)$ holds. In round $i$, Eve first sets $\lambda_i$; then $x_i$ is drawn, the source prepares $\rho^{(x_i)}_{S_iQ_i}$ as in Eq.~\eqref{eq:source_cq_app}, and the detector measures $Q_i$ with a POVM that may depend on $\lambda_i$ and on $R_{i-1}$.

The security model of Sec.~\ref{sec:security} is imposed round by round, \emph{conditionally on the past}. That is, for every round $i$ and every value $e_{i-1}$ of $E_{i-1}$:
\begin{itemize}
\item[(A1)] \emph{Inputs.} $x_i$ is distributed according to the fixed and known distribution $p(x)$, independently of $R_{i-1}$ and $E_{i-1}$. The distribution $p(x)$ is chosen by Alice and is not under the adversary's control.
\item[(A2)] \emph{Source.} The conditional states $\rho_x^{(e_{i-1})}$ satisfy the overlap bound, $F\big(\rho_0^{(e_{i-1})},\rho_1^{(e_{i-1})}\big)\ge\delta$, and the mixedness bound, $\sum_x p(x)H\big(\rho_x^{(e_{i-1})}\big)\le h_{\rm src}$.
\item[(A3)] \emph{Detector.} The memory $R_{i-1}$ is classical. Within a round, the detector's state $(\lambda_i,r_{i-1})$ is independent of $(X_i,S_i,Q_i)$; in particular, $X_i$ and $S_i$ do not reach the detector before its measurement.
\item[(A4)] \emph{No leakage from the detector.} Nothing flows from the detector (outputs or memory) to Eve or to the source, neither during the protocol nor afterwards (see the no-signalling condition, Eq.~\eqref{eq:geat_ns_v2}, below).
\end{itemize}
Correlations between rounds, as well as between $X_i$ and $S_i$ within a round, are allowed. Although Eve eventually holds $X^N$, $S^N$ and $\Lambda^N$, the round-wise independence in (A3) remains essential  -- otherwise a ``superdeterministic'' realization of the experiment would be possible. For slow drifts of the source, conditioning on the past makes the emitted states purer, so a bound $h_{\rm src}$ calibrated on the time-averaged states (Appendix~\ref{app:source_entropy_calibration}) is expected to be conservative.\\

\paragraph{No-signalling condition.}
A key assumption of the GEAT is a no-signalling condition that must hold for all channels $\mathcal{M}_i$. It ensures that Bob's internal memory $R_{i-1}$ \emph{has no influence} on how Eve's system is updated. Formally, we require that for all channels $\mathcal{M}_i$ there exists a channel
\begin{equation}
\mathcal{R}_i:\ E_{i-1}\to E_i\qquad \text{such that}\qquad
\Tr_{B_iR_i}\!\circ \mathcal{M}_i =
\mathcal{R}_i\!\circ \Tr_{R_{i-1}}.
\label{eq:geat_ns_v2}
\end{equation}
This is an equality of channels, so it also holds when the input is correlated with other systems. In particular, the joint state of $E_i$ and the past outputs $B^{i-1}$ is obtained by processing $E_{i-1}$ alone, so Eve cannot learn more about the past by interacting with Bob's device. The condition is crucial for the randomness of $B^N$ to accumulate. If $R_{i-1}$ could influence $E_i$, Eve could, e.g., learn all past outputs $B^{i-1}$ at the end of the protocol, even though each single round is random. In our model, $\mathcal R_i$ simply consists of choosing $\lambda_i$, drawing $x_i$ and running the source; by (A1)--(A4) none of these steps involves $R_{i-1}$. The condition does not restrict the flow of information from Eve to the detector (e.g.\ through $\lambda_i$), only the flow in the opposite direction.

Finally, the GEAT requires that the statistics used for parameter estimation be computable from the output and the side information. In our protocol the statistics of round $i$ are the pair $(X_i,B_i)$; in the language of Ref.~\cite{geat}, the statistics register is $C_i=(X_i,B_i)$. Since $X_i$ is contained in $E_i$, this requirement holds trivially, and using all rounds for parameter estimation costs no entropy.\\

\paragraph{Min-tradeoff function.}
The no-signalling condition ensures that the outputs $B_i$ remain shielded from Eve in future rounds, so that the entropy can accumulate. It is also necessary that each $B_i$ is random for Eve in the first place. In Appendices~\ref{app:security_mixed_states}--\ref{app:bff_app} we have described how the conditional entropy $H(B_i|E_{i-1}X_iS_i\Lambda_i)$ in our setup can be bounded from the overlap assumption, the source mixedness bound and the \emph{expected} single-round statistics
\begin{equation}
q_i(b,x)=p(x)\,p_i(b|x).
\end{equation}
Here $q$ is a hypothetical single-round distribution of the pair $(x,b)$, not the observed data. Since $p(x)$ is fixed, the bound may equivalently be written in terms of the conditionals $p(b|x)=q(b,x)/p(x)$.

An affine function $f$ of $q$ is a \emph{min-tradeoff function} if
\begin{equation}
f(q)\ \le\ H(B|X\Lambda S)
\label{eq:tradeoff_def_v2}
\end{equation}
for every realization of the single-round model of Sec.~\ref{sec:security} with statistics $q$. Here a realization consists of states with overlap bound $\delta$ and mixedness bound $h_{\rm src}$, measured by a detector whose hidden variable is independent of $XS$. For distributions $q$ that no realization produces, e.g.\ those whose $x$-marginal differs from $p(x)$, Eq.~\eqref{eq:tradeoff_def_v2} imposes no constraint.

This is the notion required by the GEAT\footnote{Formally, Ref.~\cite{geat} asks for $f(q)\le\inf_\omega H(B_i|E_i\tilde E_{i-1})_{\mathcal M_i(\omega)}$, where the infimum runs over all input states $\omega_{R_{i-1}E_{i-1}\tilde E_{i-1}}$ yielding statistics $q$, and $\tilde E_{i-1}\cong R_{i-1}E_{i-1}$ is a purifying system. Since $R_{i-1}$ is classical, conditioning on $\tilde E_{i-1}$ amounts to giving Eve a copy of $r_{i-1}$. By (A1)--(A3), conditioned on any past $e_{i-1}$, round $i$ is then an instance of the single-round model, with hidden variable $(r_{i-1},\lambda_i)$ and states $\rho_x^{(e_{i-1})}$.}. Because $f$ is affine, the entropy bound survives averaging over the rounds and allows one to trade the expected statistics for the observed frequencies.

Every dual-feasible point of our single-round SDPs yields a lower bound $H(B|X\Lambda)\ge c+\sum_{b,x}\nu_{b,x}\,p(b|x)$ that is valid for \emph{all} $p(b|x)$. For the min-entropy route, $(c,\nu_{b,x})$ follow from Eq.~\eqref{eq: affinie Hmin}; for the BFF route, from Eqs.~\eqref{eq:dual_single_node}--\eqref{eq:dual_sum}. Combining this with the source-entropy subtraction, Eq.~\eqref{eq:mixedness_subtraction_app}, gives the min-tradeoff function
\begin{equation}
f(q)\;=\;c+\sum_{b,x}\frac{\nu_{b,x}}{p(x)}\,q(b,x)\;-\;h_{\rm src}.
\label{eq:fmin_def_v2}
\end{equation}
The dual point $(c,\nu_{b,x})$, and the linearization point $w$ in the min-entropy route, are fixed before the data are collected, e.g.\ from a preliminary calibration block or an a priori model of the devices.

The second-order correction of the GEAT will depend on three properties of $f$. Writing $\varphi_{b,x}:=f(\delta_{b,x})=c+\nu_{b,x}/p(x)-h_{\rm src}$ for its value on the deterministic distribution concentrated on $(b,x)$, they are
\begin{align}
\mathrm{Max}(f)&=\max_{b,x}\varphi_{b,x},\\
\mathrm{Min}_\Sigma(f)&=\min_{q\in\Sigma}\sum_{b,x}q(b,x)\,\varphi_{b,x},\\
\mathrm{Var}_\Sigma(f)&=\max_{q\in\Sigma}\Big[\sum_{b,x}q(b,x)\,\varphi_{b,x}^2-\Big(\sum_{b,x}q(b,x)\,\varphi_{b,x}\Big)^2\Big],
\end{align}
where $\Sigma$ is the set of single-round distributions produced by some realization of the model. 
\\

\paragraph{Acceptance event.}
For a threshold $h_{\rm th}$ fixed in advance, the protocol accepts on the event
\begin{equation}
\Omega =\left\{ (x_1,b_1,\dots, x_N,b_N) :\ f\big(\mathrm{freq}\big) \geq h_{\rm th} \right\},
\label{eq:omega_v2}
\end{equation}
and aborts otherwise. Here, by Eqs.~\eqref{eq:freq_v2} and \eqref{eq:fmin_def_v2},
\begin{equation}
f(\mathrm{freq})=c+\sum_{b,x}\nu_{b,x}\,\frac{n_{b,x}}{N\,p(x)}-h_{\rm src},
\end{equation}
which involves the designed input distribution $p(x)$, not the empirical $n_x/N$. The threshold has a simple interpretation. If the devices behaved i.i.d.\ with expected
statistics equal to the observed frequencies, $q_i(b,x)=\mathrm{freq}(b,x)$ for all $i$, then on
$\Omega$ the min-tradeoff property \eqref{eq:tradeoff_def_v2} would guarantee a single-round
entropy $H(B_i|E_i)\ge f(\mathrm{freq})\ge h_{\rm th}$. The GEAT shows that, up to the
finite-size corrections in Eq.~\eqref{eq:geat_bound}, the same rate $h_{\rm th}$ per round
is certified without assuming i.i.d.\ behavior.

The threshold also controls a trade-off. A higher $h_{\rm th}$ certifies more entropy upon acceptance, but honest devices fail the test more often. Since $f(\mathrm{freq})$ concentrates around its expected value with fluctuations of order $\sqrt{\mathrm{Var}(f)/N}$, completeness is ensured by choosing $h_{\rm th}$ a few standard deviations below the expected honest value. In practice, when the honest devices are subject to drifts and fluctuations, it can be advantageous to choose $h_{\rm th}$ even lower.\\

\paragraph{Final statement.}
Conditionally on $\Omega$, the GEAT~\cite[Thm.~4.3]{geat} implies the following. For any $\alpha\in(1,3/2)$, $\epsilon\in(0,1)$ and $\epsilon_{\rm acc}\in(0,1]$, either $\Pr[\Omega]<\epsilon_{\rm acc}$, or
\begin{equation}
\frac{1}{N}H_{\rm min}^{\epsilon}(B^N|E_N)_{\rho_{|\Omega}}
\ \ge \ H_{\rm GEAT} :=
h_{\rm th}
-
\frac{\alpha-1}{2-\alpha}\frac{\ln 2}{2}V^2
-\frac{1}{N}\frac{g(\epsilon)+\alpha\log(1/\epsilon_{\rm acc})}{\alpha-1}
-\Big(\frac{\alpha-1}{2-\alpha}\Big)^{\!2}K'(\alpha),
\label{eq:geat_bound}
\end{equation}
with
\begin{align}
&g(\epsilon)=-\log\!\big(1-\sqrt{1-\epsilon^2}\big),
\qquad
V=\log\big(2|\mathcal{B}|^2+1\big)+\sqrt{2+\mathrm{Var}_\Sigma(f)},\\
&K'(\alpha)= \frac{(2-\alpha)^3}{6(3-2\alpha)^3\ln2}\,2^{\frac{\alpha-1}{2-\alpha}\left(2\log |\mathcal{B}|+\mathrm{Max}(f)-\mathrm{Min}_\Sigma(f)\right)}\ln^3\!\Big(2^{2\log |\mathcal{B}|+\mathrm{Max}(f)-\mathrm{Min}_\Sigma(f)}+e^2\Big),
\end{align}
where $|\mathcal{B}|$ is the number of measurement outcomes. Here we made two standard adjustments of the bound, as compared to  its statement in~\cite[Thm.~4.3]{geat}. First, the leading term $\min_{\{x_1,b_1,\dots,x_N,b_N\}\in\Omega} f(\text{freq}(b,x))$ was replaced by $h_{\rm th}$, since only the events satisfying $f(\text{freq}(b,x))\geq h_{\rm th}$ are accepted. Second, the unknown $\Pr[\Omega]$ was replaced by a parameter $\epsilon_{\rm acc}$. This replacement works because if $\Pr[\Omega]<\epsilon_{\rm acc}$, Eq.~\eqref{eq:soundness_v2} holds with $\epsilon_{\rm sound}=\epsilon_{\rm acc}$. Otherwise, choosing $\ell=NH_{\rm GEAT}-2\log(1/\epsilon_{\rm PA})$ in Eq.~\eqref{eq:ell_v2} gives a distance of at most $2\epsilon+\epsilon_{\rm PA}$. The protocol is therefore $\epsilon_{\rm sound}$-sound with
\begin{equation}
\epsilon_{\rm sound}\ \le\ \epsilon_{\rm acc}+2\epsilon+\epsilon_{\rm PA}.
\end{equation}

Choosing $\alpha=1+O(1/\sqrt{N})$, the correction terms in Eq.~\eqref{eq:geat_bound} are of order $O(1/\sqrt N)$, and $H_{\rm GEAT}\to h_{\rm th}$ as $N\to\infty$; the dimension of Eve's system does not enter. Since $E_N\supseteq X^NS^N\Lambda^N$, data processing gives $H_{\rm min}^{\epsilon}(B^N|X^NS^N\Lambda^N)_{\rho_{|\Omega}}\ge H_{\rm min}^{\epsilon}(B^N|E_N)_{\rho_{|\Omega}}$. The certified randomness is thus unpredictable even given complete knowledge of the inputs and of all classical fluctuations of the source and the detector.

\section{Implementations, simulations, and source-entropy calibration}
\label{app:impl_sim_exp}

In this appendix we collect the implementation-specific details used in the numerical and experimental analysis. In the previous appendices, we derived the entropy-certification tools used in the paper: the min-entropy SDP, the BFF lower bound on the conditional entropy, and the finite-size correction based on GEAT. Here we apply these tools to the two optical implementations considered in the experiment: $(i)$ photon-number encoding with a single-photon detector and $(ii)$ binary phase-shift keying (BPSK) with homodyne detection. All experimental data together with the code used for numerical simulations and entropy certification are available at \cite{qrngsdpbounds}.

For each implementation, we first give the optical model and the corresponding detection probabilities, then describe the numerical simulations, and finally summarize the experimental setup and the quantities extracted from the measured data. Throughout this appendix, a coherent state of complex amplitude $\alpha$ is written as
\begin{equation}
    \ket{\alpha}
    =
    e^{-|\alpha|^2/2}
    \sum_{n=0}^{\infty}
    \frac{\alpha^n}{\sqrt{n!}}\ket{n},
    \label{eq:coherent_state_app}
\end{equation}
with mean photon number $\mu=|\alpha|^2$. The overlap between coherent states is therefore controlled by $\mu$. In particular, we have that $\abs{\braket{0}{\alpha}}=\exp(-\mu/2)$, and $\abs{\braket{\alpha}{-\alpha}}=\exp(-2\mu)$.\\

In practice, the intensity of the generated coherent state is subject to random fluctuations. In our security model this is accounted for by the source-entropy term $h_{\rm src}$. The calibration of this term is described in Sec.~\ref{app:source_entropy_calibration}.

\subsection{On-off keying}
\label{app:photon_number_impl}

\subsubsection{Implementation and detection model}
\label{app:photon_number_detection_model}

As described in the main text, the protocol is defined by setting $\ket{\psi_0}=\ket{0}$ and $ \ket{\psi_1}=\ket{\alpha}$, resulting in overlap $\delta= \abs{\braket{\psi_0}{\psi_1}}= \abs{\braket{0}{\alpha}}=e^{-\mu/2}$. Bob measures the incoming optical pulse with a single-photon detector. A click is assigned to the output $b=1$, while no click is assigned to $b=0$. In the ideal case, this corresponds to the two-outcome POVM
\begin{equation}
    M_0=\ketbra{0},
    \qquad
    M_1=\id-\ketbra{0}.
\label{eq:photon_number_ideal_povm_app}
\end{equation}
This implementation can be viewed as an unambiguous state-exclusion-type measurement (see Ref.~\cite{Brask2017}): the vacuum state cannot produce a click, while $\ket{\alpha}$ may produce either a click or no click. Including a detector efficiency $\eta$ and a dark-count probability $d_{\rm c}$ per detection window, the conditional probabilities are modeled as
\begin{align}
    p(1|0) &= d_{\rm c},
    &
    p(0|0) &= 1-d_{\rm c},
    \nonumber\\
    p(1|1) &= 1-(1-d_{\rm c})e^{-\eta\mu},
    &
    p(0|1) &= (1-d_{\rm c})e^{-\eta\mu}.
    \label{eq:photon_number_probabilities_app}
\end{align}
These probabilities are used as input to the entropy-certification SDP. In simulations including detector dead time, the detected rate is corrected using the dead-time correction appropriate for the repetition rate $f_{\rm rep}$ and the detector dead time $t_{\rm d}$ as in \cite{Brask2017}.
\subsubsection{Numerical simulations}
\label{app:photon_number_simulations}

The photon-number implementation provides a useful benchmark for comparing the entropy bounds. For each value of the coherent-state amplitude $\alpha$, we compute both the min-entropy bound and the BFF lower bound on the conditional entropy from the conditional distribution $p(b|x)$. We then repeat the same numerical analysis after including detector imperfections, source fluctuations, and finite-size corrections. 

We use detector efficiency $\eta=0.7$, dark-count probability $d_{\rm c}=10^{-6}$, a pulse rate of 50 MHz and a dead time of $t_d=34$ ns as in \cite{Brask2017}. For finite-size analysis, we use $N=10^5$ points. Source fluctuation is modeled by adding some Gaussian noise to the value of $\alpha$. Finite-size effects are studied using Monte Carlo simulations. 

Since randomness is mainly produced when the coherent state is sent, biased inputs can increase the certified entropy. In the simulations and in the experimental realization, we use $p(1)=\frac78$ and $p(0)=\frac18$, as in Ref.~\cite{Brask2017}. This bias increases the certified entropy, since the vacuum input mainly monitors the measurement device, while the coherent-state input produces the random click/no-click behavior.

\begin{figure}[h!]
    \centering

    \begin{subfigure}[b]{0.47\textwidth}
        \centering
        \includegraphics[width=\linewidth]{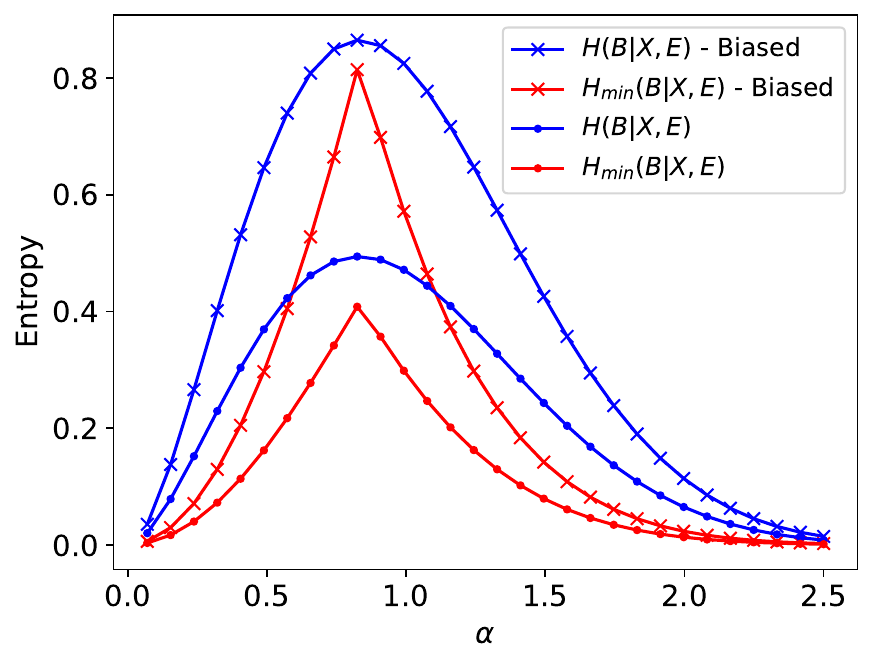}
        \caption{Ideal case.}
        \label{fig:photon_number_perf}
    \end{subfigure}
    \hfill
    \begin{subfigure}[b]{0.47\textwidth}
        \centering
        \includegraphics[width=\linewidth]{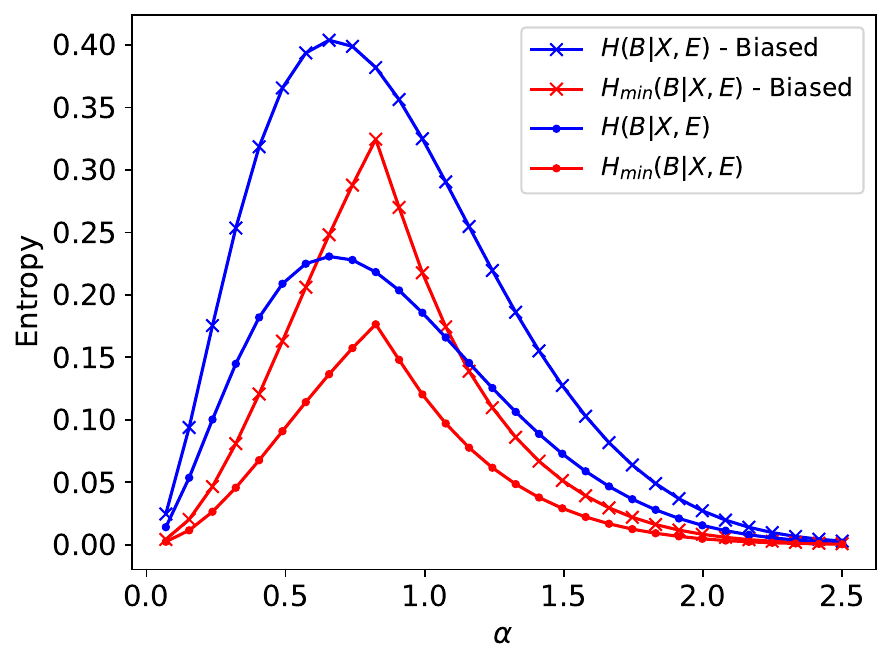}
        \caption{Imperfect detector.}
        \label{fig:photon_number_detector}
    \end{subfigure}

    \vspace{0.25cm}

    \begin{subfigure}[b]{0.47\textwidth}
        \centering
        \includegraphics[width=\linewidth]{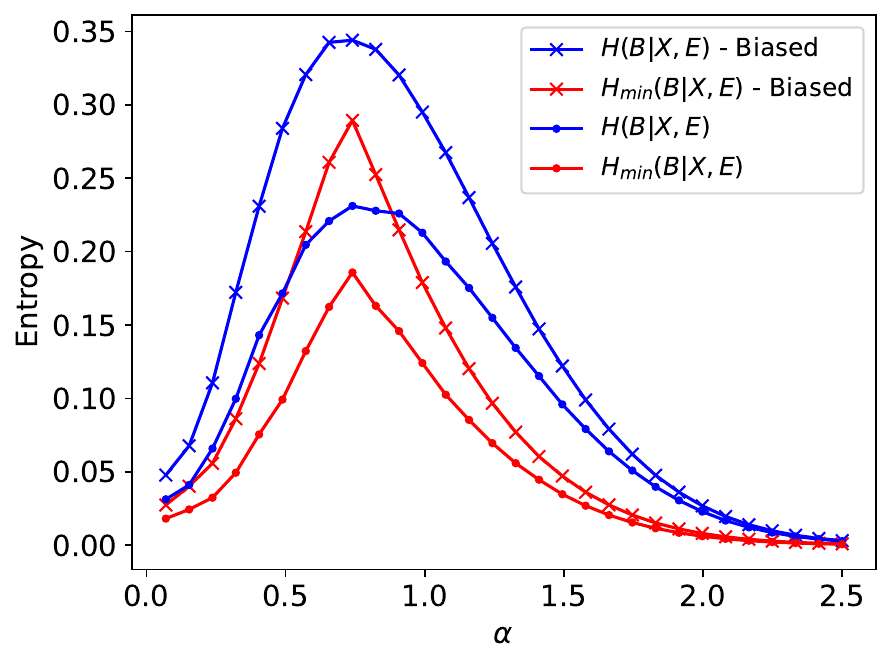}
        \caption{Imperfect source and detector.}
        \label{fig:photon_number_source}
    \end{subfigure}
    \hfill
    \begin{subfigure}[b]{0.47\textwidth}
        \centering
        \includegraphics[width=\linewidth]{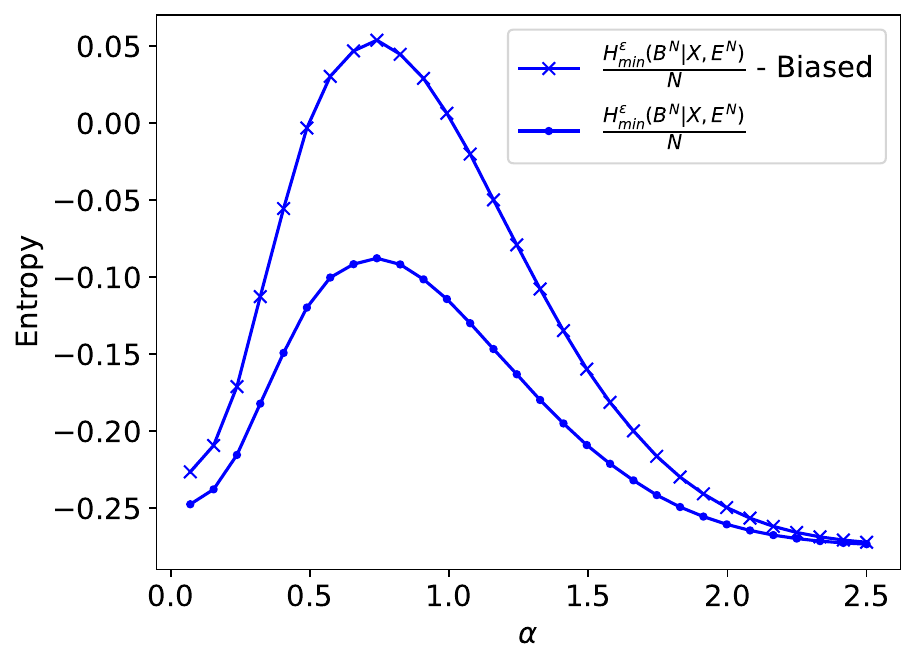}
        \caption{Finite-size effects.}
        \label{fig:photon_number_finite}
    \end{subfigure}

    \caption{Numerical entropy bounds for the photon-number implementation in the classical-side-information model. The plots show lower bounds on the min-entropy and on the conditional entropy obtained from the BFF method as a function of the coherent-state amplitude $\alpha$. The four panels compare the ideal case, detector imperfections, source imperfections, and the additional finite-size correction.}
    \label{fig:photon_number_entropy_bounds_app}
\end{figure}

Figure~\ref{fig:photon_number_entropy_bounds_app} shows that the BFF conditional-entropy bound gives a larger certified rate than the min-entropy bound, as expected. The effect of biased inputs is also visible: the maximum entropy increases from approximately $0.5$ bits per round for unbiased inputs to approximately $0.9$ bits per round for our bias choice $p(1)=7/8$. The simulations also show that the on-off keying implementation remains robust in the presence of imperfections, which is important in practice.

\subsubsection{Experimental setup and real-data analysis}
\label{app:photon_number_experiment}

The experimental setup for the photon-number implementation is shown in Fig.~\ref{fig:photon_number_implementation} of the main text. The state-preparation and measurement stages are controlled by an FPGA. A pulsed laser at wavelength $\lambda=637\,{\rm nm}$ generates weak coherent pulses at a repetition rate of $50\,{\rm MHz}$. A monitoring photodiode collects back-emitted light and is used to estimate the emitted optical power and hence the mean photon number $\mu$. The measurement stage consists of an \textit{ID101 OEM Visible Counter} single-photon detector. In the experimental data considered here, the detector efficiency is approximately $\eta=0.25$, the dark-count rate is approximately $100\,{\rm Hz}$, and the detector dead time is approximately $45\,{\rm ns}$. The coherent-state amplitude used in the experiment is $\alpha\simeq0.58$, and the input distribution is biased with $p(1)=7/8$. The FPGA records the input-output pairs and estimates the conditional probabilities $p(b|x)$. Block sizes of $N=5\times10^7$ were used. 

\begin{figure}[h!]
    \centering

    \begin{subfigure}[t]{0.47\textwidth}
        \centering
        \includegraphics[width=\linewidth]{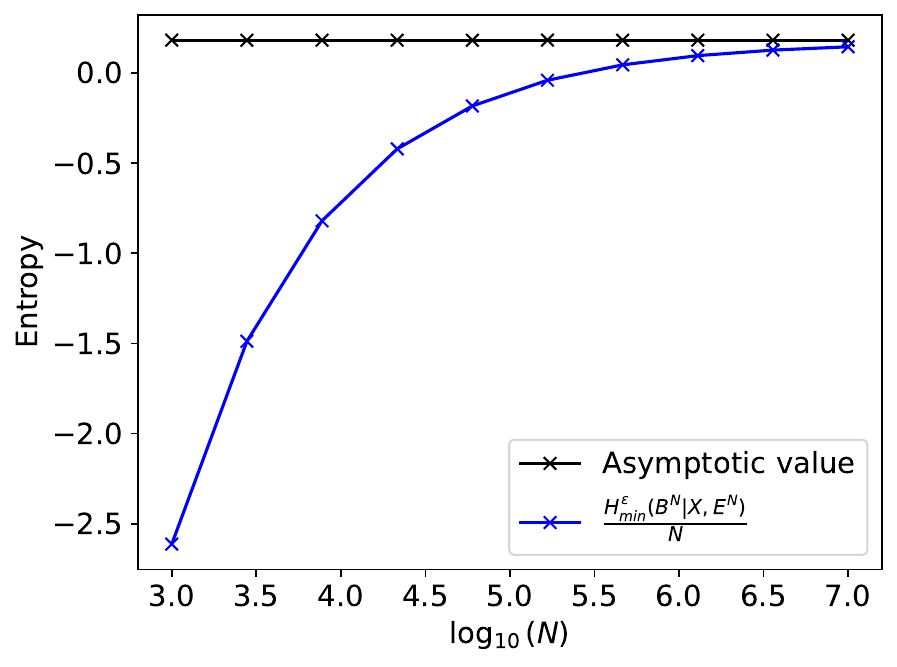}        \label{fig:photon_number_block_size_sim_app}
    \end{subfigure}

    \caption{Smooth min-entropy per round as a function of the block size $N$ for simulated data with $\alpha\simeq0.58$. A positive certified rate is obtained for block sizes of order $N\simeq10^{5}$.}
    \label{fig:photon_number_block_size_comparison_app}
\end{figure}

We also perform a simulation using the parameters of the experiment to obtain the minimal block size necessary to obtain a positive finite-size corrected entropy $H_{\rm GEAT}$. This is shown in Fig.~\ref{fig:photon_number_block_size_comparison_app} and one can see that we only need $\approx10^{5}$ points. 

For the experimental data, the min-entropy method gives
\begin{equation}
    H_{\min}\simeq0.0808
    \qquad
    \text{bits/round}.
\end{equation}

Using instead the BFF conditional-entropy bound, the asymptotic single-round entropy increases to
\begin{equation}
    H_{\rm BFF}\simeq0.1199
    \qquad
    \text{bits/round}.
\end{equation}

This corresponds to a relative increase of around $50\%$ with respect to the min-entropy rate, illustrating the advantage of bounding the conditional von Neumann entropy directly rather than using the more conservative min-entropy bound.

The $h_{\rm src}$ term can be computed from experimental data (see Appendix~\ref{app:source_entropy_calibration}) and gives 

\begin{equation}
    h_{\rm src} \approx 4.07497\times10^{-3}\qquad\text{bits/round}
\end{equation}

After applying the GEAT finite-size correction to the real data, the certified entropy rate is
\begin{equation}
    H_{\rm GEAT}\simeq0.0977
    \qquad
    \text{bits/round}.
\end{equation}

We can observe that the finite-size correction is quite noticeable, even though a large block size was used: $N=5\times10^7$. This is probably due to the large $h_{\rm src}$ term as well as poor experimental parameters ($\eta=0.25$). Still, a positive amount of entropy can be certified.

The comparison between $H_{\min}$ and $H_{\rm BFF}$ shows that the BFF method gives a noticeably tighter entropy certification for the same experimental data. The obtained entropy rate is lower than in the idealized photon-number simulations, mainly because of the finite detector efficiency and the presence of dark counts. Nevertheless, the data still certify a positive entropy rate, demonstrating the robustness of the protocol under realistic experimental conditions.

\subsection{BPSK implementation}
\label{app:bpsk_impl}

\subsubsection{Implementation and detection model}
\label{app:bpsk_detection_model}

As discussed in the main text, Alice encodes the input bit in two coherent states with opposite phases: $\ket{\psi_0}=\ket{\alpha}$ and 
$ \ket{\psi_1}=\ket{-\alpha}$, with overlap $\delta=\abs{\braket{\alpha}{-\alpha}}=e^{-2|\alpha|^2}=
    e^{-2\mu}$. Bob measures the $X$ quadrature using homodyne detection. For real $\alpha$, the wavefunction in the $X$-quadrature basis is
\begin{equation}
    \braket{y}{\pm\alpha}
    =
    \pi^{-1/4}
    \exp\!\left[-\frac12\left(y\mp\sqrt{2}\alpha\right)^2\right],
\end{equation}
and hence the quadrature distribution is
\begin{equation}
    p(y|x)
    =
    \frac{1}{\sqrt{\pi}}
    \exp\!\left[-\left(y-(-1)^x\sqrt{2}\alpha\right)^2\right],
    \label{eq:bpsk_quadrature_distribution_app}
\end{equation}
up to the convention chosen for the labels $x=0,1$.

In the binary-outcome version, Bob assigns the output according to the sign of the measured quadrature. With the convention that $b=0$ corresponds to the positive half-axis and $b=1$ to the negative half-axis, the probabilities are
\begin{align}
    p(0|0)
    &=
    \frac12\left(1+\erf(\sqrt{2}\alpha)\right),
    &
    p(1|0)
    &=
    \frac12\left(1-\erf(\sqrt{2}\alpha)\right),
    \nonumber\\
    p(0|1)
    &=
    \frac12\left(1-\erf(\sqrt{2}\alpha)\right),
    &
    p(1|1)
    &=
    \frac12\left(1+\erf(\sqrt{2}\alpha)\right).
    \label{eq:bpsk_binary_probabilities_app}
\end{align}
This binary version corresponds to a minimum-error discrimination strategy.

\subsubsection{Numerical simulations: binary BPSK}
\label{app:bpsk_binary_simulations}

The BPSK numerical simulations use the probabilities in Eq.~\eqref{eq:bpsk_binary_probabilities_app} as input to the entropy-certification SDP. As for the photon-number implementation, we compare the min-entropy bound with the BFF conditional-entropy bound and then include imperfections and finite-size corrections.

In simulations, we use the simple model described in \cite{Rusca2020} to approximate experimental data. The conditional probabilities are modeled as \begin{equation}
    p(b|x)=(1-p_{noise})p^{id}(b|x)+p_{noise}\frac{1}{2}
\end{equation}
where $p^{id}(b|x)$ are the theoretical BPSK conditional probabilities as described in Eq.~(\ref{eq:bpsk_binary_probabilities_app}) and $p_{noise}$ is an arbitrary value, representing how noisy the experiment is. The experimental data typically fit with a value of $p_{noise}\approx0.6$.

\begin{figure}[h!]
    \centering

    \begin{subfigure}[b]{0.47\textwidth}
        \centering
        \includegraphics[width=\linewidth]{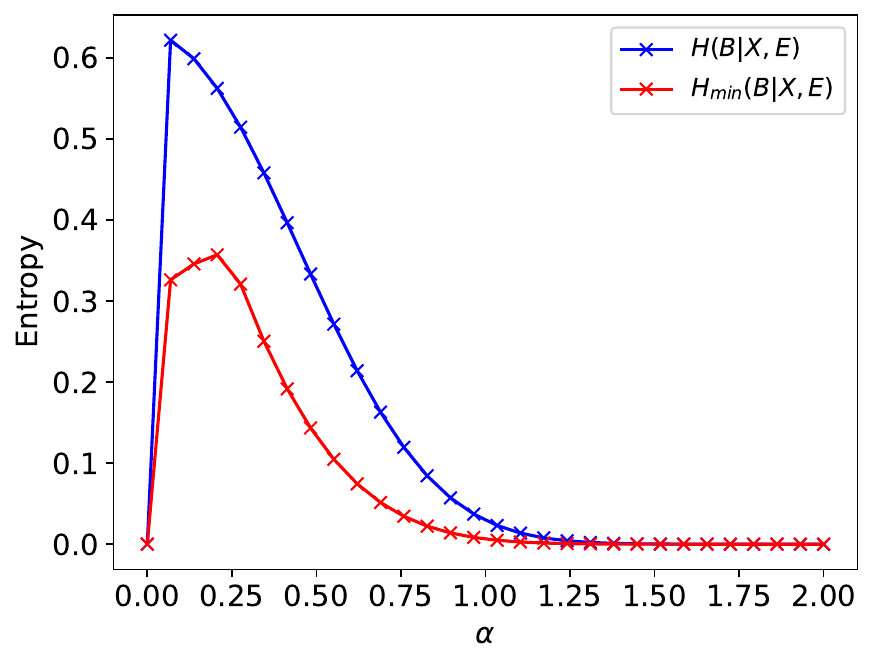}
        \caption{Ideal case.}
        \label{fig:bpsk_perf}
    \end{subfigure}
    \hfill
    \begin{subfigure}[b]{0.47\textwidth}
        \centering
        \includegraphics[width=\linewidth]{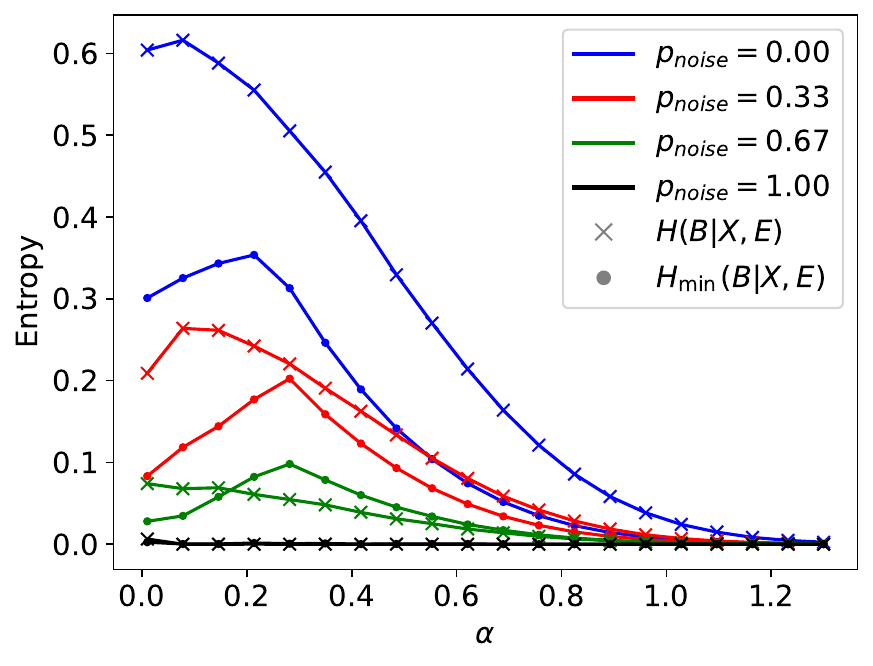}
        \caption{Using $p_{noise}$ model.}
        \label{fig:bpsk_bad_source}
    \end{subfigure}

    \begin{subfigure}[b]{0.47\textwidth}
        \centering
        \includegraphics[width=\linewidth]{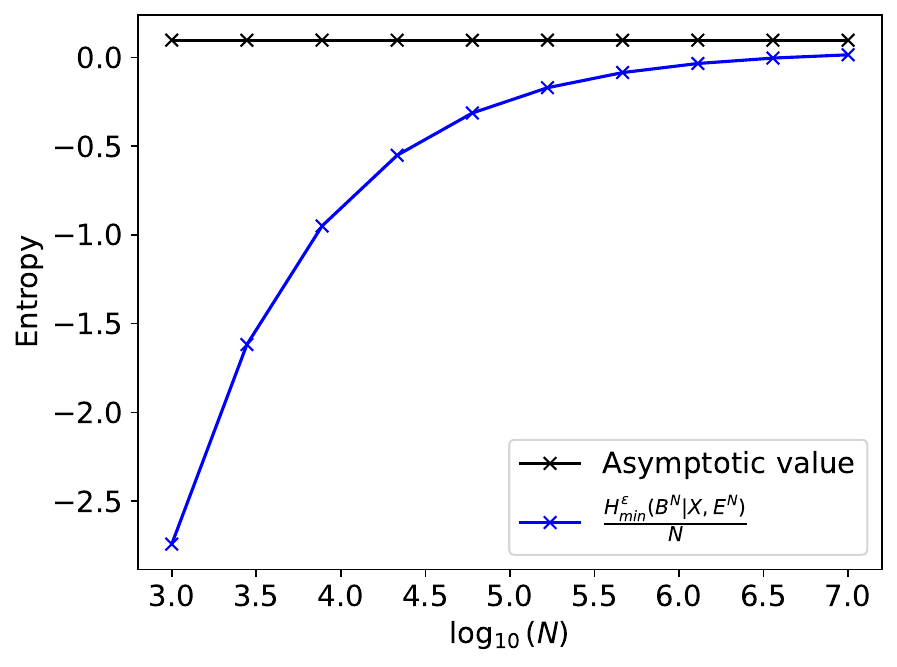}
        \caption{Block-size study with $p_{noise}=0.6$.}
        \label{fig:bpsk_block_size}
    \end{subfigure}

    \caption{Numerical entropy bounds for the binary BPSK implementation in the classical-side-information model. The plots show lower bounds on the min-entropy and on the conditional entropy obtained from the BFF method as a function of the coherent-state amplitude $\alpha$. The panels compare the ideal case, evolution using different values of $p_{noise}$ and the dependence on the block size $N$.}
    \label{fig:bpsk_binary_entropy_bounds_app}
\end{figure}

Figure~\ref{fig:bpsk_binary_entropy_bounds_app}(a) shows a different behavior from the photon-number implementation. At $\alpha=0$, the two BPSK states coincide and no randomness can be certified. As $\alpha$ increases, the quadrature distributions separate and the output probabilities become nontrivial, leading to a sharp increase in the certified entropy. This is characteristic of the minimum-error discrimination structure of binary BPSK.

One can also note that introducing noise has the effect of making $H_{\rm min}>H_{\rm BFF}$. That is probably due to the fact that $H_{\rm BFF}$ is obtained from a hierarchy of SDPs. One could go to higher ranks to see better convergence, but this would make the computation heavier. 

The finite-size analysis shows that binary BPSK seems more sensitive to finite-size corrections than the photon-number implementation. For the usual block size $N=10^5$, the finite-size-corrected value can become negative under the fluctuating-amplitude model, so no entropy is certified. The block-size scan indicates that block sizes of order $N\simeq10^{5.5}$ are needed to obtain a positive certified rate in this model.

\subsubsection{Experimental setup and results}
\label{app:bpsk_experiment}

The experimental setup for the BPSK implementation is shown in Fig.~\ref{fig:bpsk_implementation} of the main text. A distributed-feedback laser operating in continuous-wave mode at wavelength $1550\,{\rm nm}$ provides both the local oscillator for homodyne detection and the optical field used for state generation. The preparation stage uses a phase modulator driven by the FPGA at $1\,{\rm GHz}$ to encode the states $\ket{\alpha}$ and $\ket{-\alpha}$. A variable optical attenuator then reduces the intensity to the desired mean photon number.

The prepared signal is interfered with the local oscillator at the homodyne detector, and the resulting photocurrent is recorded by the FPGA. The measured quadrature values are post-processed by applying a thresholding rule. Since the input sequence sent to the phase modulator is known, the conditional probabilities $p(b|x)$ can be estimated directly from the recorded data.

Measurements were performed for five different mean photon numbers,
$\mu\in\{0.05,\,0.07,\,0.15,\,0.25,\,0.35\}$, with the two input states chosen with equal probability (unbiased input $x$). For each value of $\mu$, the experimental analysis should report the measured conditional probabilities and the corresponding entropy bounds. Block sizes of $N=5\times10^7$ were used. 

\begin{table*}
    \begin{ruledtabular}
    \begin{tabular}{l c c c r}
        Implementation & $H_{\rm min}$ & $H_{\rm BFF}$ & $h_{\rm src}$ ($10^{-6}$ bits/round) & final bitrate ($H_{\rm GEAT}$)\\
        \hline
        $\mu=0.05$ & 0.1045& 0.0877& 2.10156 & 0.0870\\
        $\mu=0.07$ & 0.1299& 0.0915& 2.88492& 0.1111\\
        $\mu=0.15$ & 0.0837& 0.0649& 5.90405& 0.0672\\
        $\mu=0.25$ & 0.0550& 0.0497& 9.52962& 0.0399\\
        $\mu=0.35$ & 0.0325& 0.0286& 13.05518& 0.0186\\
    \end{tabular}
    \end{ruledtabular}
         \caption{ Table of experimental results for the BPSK experiment. For each implementation, we provide the asymptotic rates obtained via the min-entropy approach and via BFF, the entropy correction for the source, as well as the finite-size rate via generalized entropy accumulation.}
\label{tab:photon_number_experimental_results_appendix}
\end{table*}

As in the simulation, experimental results in Table~\ref{tab:photon_number_experimental_results_appendix} show that $H_{\rm min}>H_{\rm BFF}$. However, we can see now that the finite-size correction is less important. Again, the block size used was $N=5\times10^7$, and we can also observe that the $h_{\rm src}$ term is about 1000 times less important than in the on-off keying implementation. We obtain comparable values of finite-size certified entropy as for the on-off keying implementation when using $\mu=0.07$. This shows that the BPSK implementation is also robust to noise, even when considering finite-size and source-fluctuation effects.

\subsection{Source-entropy calibration}
\label{app:source_entropy_calibration}

The mixed-source security model requires an upper bound on the source-entropy contribution
\begin{equation}
   \sum_x p(x)H(\rho_x) \leq  h_{\rm src} 
\end{equation}
which enters the subtraction in
Eq.~\eqref{eq:mixedness_subtraction_app}.  To model the source we assume that it produces coherent states $\ket{\alpha}$ with fixed phase and a random amplitude $|\alpha|$. To estimate the entropy we can assume $\alpha$ real without loss of generality, then
\begin{equation}
    \rho_x
    =
    \int d\alpha\,
    P(\alpha|x)\, \ketbra{\alpha}, \qquad \text{with}
    \qquad
    \bar\alpha_x=\langle\alpha\rangle_{x},
    \quad
    \bar\mu_x=\langle\alpha^2\rangle_{x},  \quad {\rm Var}_{\rho_x}[\alpha] = \bar \mu_x - \bar \alpha_x^2
\end{equation}
where the averages are taken over the distribution $P(\alpha|x)$ for a fixed input $x$, supported on $\alpha\geq 0$.  In the main text, we have shown that its entropy satisfies
\begin{equation}
    H(\rho_x)
    \le h_{\rm Gibbs}\Big({\rm Var}_{\rho_x}[\alpha]\Big)
    \label{eq:calibration_thermal_bound}
\qquad \text{with} \qquad
    h_{\rm Gibbs}(\mu)
    =
    (\mu+1)\log_2(\mu+1)-\mu\log_2\mu.
\end{equation}
The remaining task is thus to estimate the amplitude variance ${\rm Var}_{\rho_x}[\alpha]$.\\

Note that attenuation of a source by a factor $\eta$ (loss channel of that transmission) maps  ${\rm Var}[\alpha] \to \eta {\rm Var}[\alpha]$. To describe the intrinsic relative fluctuations of the source intensity (or amplitude), unaffected by attenuation, it is thus convenient to define the variance normalized by the mean photon number
\begin{align}
    {\rm RF}_{\rho_x}[\alpha]:=\frac{{\rm Var}_{\rho_x}[\alpha]}{\bar \mu_x} = 1- \frac{\bar {\alpha}_x^2}{\bar \mu_x} \qquad \text{with}\qquad H(\rho_x )\leq h_{\rm Gibbs}\big(\bar \mu_x \,{\rm RF}_{\rho_x}[\alpha]\big).
\end{align}

To estimate the relative fluctuation of the source in the two experiments reported in the main text, we used different approaches. These are presented below.

\subsubsection{On-off keying source: a confidence interval on the relative fluctuation from the $g^{(2)}$ measurement }
\label{app:pn_source_entropy}

\begin{figure}
    \centering
    \includegraphics[width=0.7\linewidth]{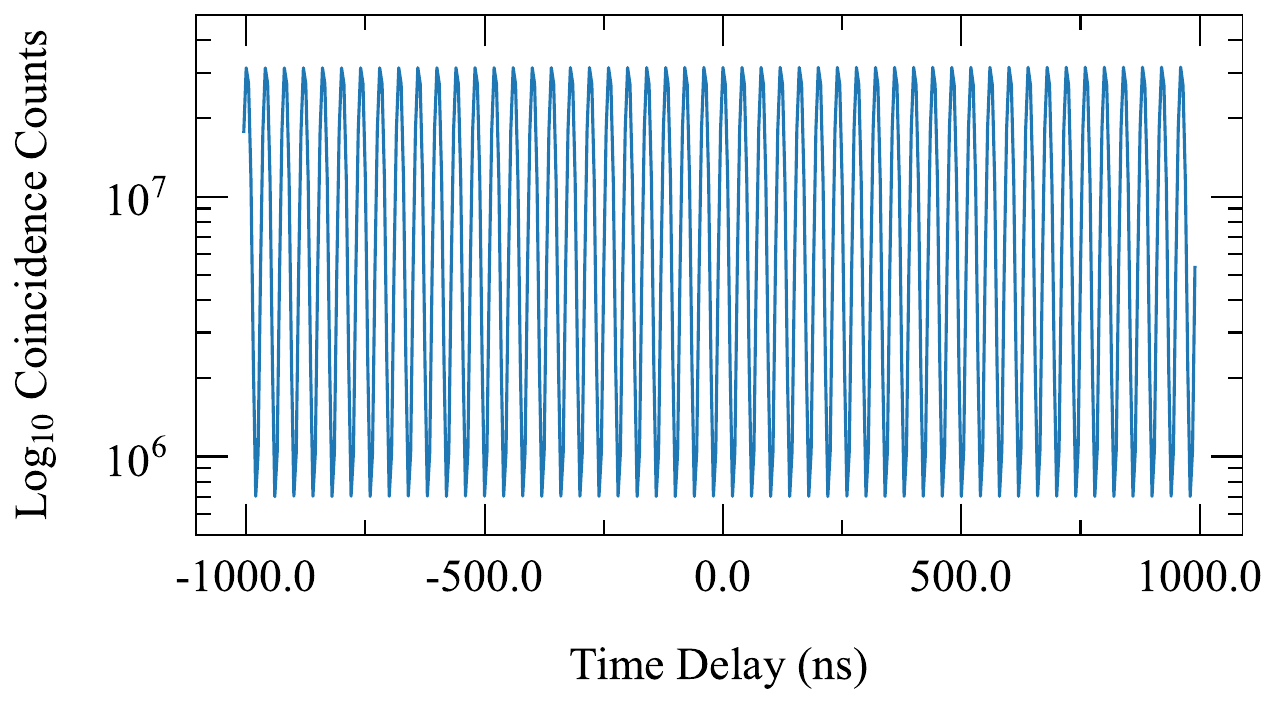}
    \caption{Sample plot of the cross-correlation measurement for bounding the on-off keying source entropy between laser pulses. The histogram binning used was 5ns, with the source laser pulsed with a periodic on-off pattern, with pulse slots having a period of 40ns. The full histogram spans 15$\mu$s, giving 374 peaks including the zero-delay peak.}
    \label{fig:g2_zoomed}
\end{figure}

 For the on-off keying setup, the source laser power was found to be too low ($\sim$8nW) to be reliably measured with photodiodes to infer the pulse-to-pulse intensity fluctuations. As such, we performed a Hanbury Brown--Twiss measurement \cite{Loudon}: The pulsed laser light was attenuated and split on a 50:50 beamsplitter onto modes that are each sent to superconducting nanowire single-photon detectors (SNSPDs), after which a timetagger was used to assign timestamps/timetags to every click event. Using custom software, a full cross-correlation was done on-the-fly on the two incoming timetag streams: The all-to-all timetag differences were calculated and binned in a zero-centered time delay histogram (Fig.~\ref{fig:g2_zoomed}).

Consider the coherent state $\ket{\alpha}$ (real amplitude) incident on the beamsplitter, followed by the two SNSPDs, with aggregate detection efficiencies $\eta_{\text{A}}$ and $\eta_\text{B}$ for the two detection modes, which include both loss and detector efficiency. Denoting by $C_\text{A}$ ($C_\text{B}$) the events where the bottom (top) detector clicks, and by $C_\text{AB}=C_\text{A}\wedge C_\text{B}$ a coincidence (both click), we find that their probabilities for a given $\alpha$ are given by
\begin{align}\label{eqapp: cl A}
{\rm Pr}[C_\text{A}\,|\,\alpha] &= 1-e^{-\eta_\text{A}\alpha^2} = \eta_\text{A}\alpha^2 + O(\alpha^4)\\
{\rm Pr}[C_\text{B}\,|\,\alpha] &= 1-e^{-\eta_\text{B}\alpha^2} = \eta_\text{B}\alpha^2 + O(\alpha^4)\\
{\rm Pr}[C_\text{AB}\,|\,\alpha] &= (1-e^{-\eta_\text{A}\alpha^2})(1-e^{-\eta_\text{B}\alpha^2}) = \eta_\text{A}\eta_\text{B}\,\alpha^4 + O(\alpha^6). \label{eqapp: cl AB}
\end{align}
In our model, across the rounds $i$ of the experiment, $\alpha$ is not fixed but forms a sequence of i.i.d. random variables, for which we want to estimate the relative fluctuation 
\begin{equation}\label{eq: RF_main}
  \mathrm{RF}[\alpha]:=\frac{\mathrm{Var}[\alpha]}{\mathbb{E}[\alpha^2]}.
\end{equation}
With the above expressions we find 
\begin{equation}
    {\rm Pr}[C_{\text{A(B)}}] := \mathbb{E}\left[\frac{1}{N} \sum_{i=1}^N C_{\text{A(B)},i} \right] \approx \eta_{\text{A(B)}}\,   \mathbb{E}[\alpha^2],\qquad 
     {\rm Pr}[C_{\text{AB}}] :=  \mathbb{E}\left[\frac{1}{N} \sum_{i=1}^N C_{\text{AB},i} \right] \approx \eta_{\text{A}}\eta_{\text{B}}\,  \mathbb{E}[\alpha^4],
     \label{eq: RF_main2}
\end{equation}
where $\rm Pr[C]$ is the click probability per round for a total number of measurement rounds $N$. The relative fluctuation can be estimated as follows:

\begin{proposition}[Confidence bound on the relative fluctuation of $\alpha$]\label{prop:relvar-bound}
Let $\alpha$ be i.i.d.\ over $N$ rounds and write
$a=\mathbb{E}[\alpha^2]$, $b=\mathbb{E}[\alpha^4]$, and consider the relative fluctuation $\mathrm{RF}[\alpha]$ in Eq.~\eqref{eq: RF_main}. So we have
\begin{equation}
  {\rm Pr}[C_{\text{A}}]=\eta_{\text{A}}\,a,\qquad
  {\rm Pr}[C_{\text{B}}]=\eta_{\text{B}}\,a,\qquad
  {\rm Pr}[C_{\text{AB}}]=\eta_{\text{A}}\eta_{\text{B}}\,b .
\label{eq: bound_proof1}
\end{equation}
Fix $\varepsilon\in(0,1)$ and $\delta=\varepsilon/3$. Taking the total number of observed singles and coincidence counts $CC_{\text{A}}$, $CC_{\text{B}}$, and $CC_{\text{AB}}$, define the Clopper--Pearson bounds
\begin{align}
  p^{\rm up}_\delta(CC, N)&=\mathrm{B}^{-1}\!\big(1-\delta;\,CC+1,\,N-CC\big), &
  p^{\rm lo}_\delta(CC,N)&=\mathrm{B}^{-1}\!\big(\delta;\,CC,\,N-CC+1\big),
\end{align}
where $\mathrm{B}^{-1}(q;\mu,\nu)$ is the $q$-quantile of the Beta$(\mu,\nu)$ distribution, with the conventions $p^{\rm up}=1$ for $CC=N$ and $p^{\rm lo}=0$ for $CC=0$. Set
\begin{equation}
  \rm Pr[C_{\text{A}}]^{\rm lo}=p^{\rm lo}_\delta(CC_{\text{A}},N),\qquad
  \rm Pr[C_{\text{B}}]^{\rm lo}=p^{\rm lo}_\delta(CC_{\text{B}},N),\qquad
  \rm Pr[C_{\text{AB}}]^{\rm up}=p^{\rm up}_\delta(CC_{\text{AB}},N).
\end{equation}
Then, with probability at least $1-\varepsilon$,
\begin{equation}
  \mathrm{RF}[\alpha]\;\le\;1-\frac{\rm Pr[C_{\text{A}}]^{\rm lo}\,\rm Pr[C_{\text{B}}]^{\rm lo}}{\rm Pr[C_{\text{AB}}]^{\rm up}} .
\end{equation}
\end{proposition}

\begin{proof}

First, by H\"older's inequality, $a=\mathbb{E}[\alpha^2]\le \mathbb{E}[\alpha]^{2/3}\,\mathbb{E}[\alpha^4]^{1/3}$, hence
$\mathbb{E}[\alpha]^2\ge a^3/b$ and
\begin{equation}
  \mathrm{RF}[\alpha]=1-\frac{\mathbb{E}[\alpha]^2}{\mathbb{E}[\alpha^2]}\le  1-\frac{a^2}{b}.
\end{equation}
Here, since $\rm Pr[C_{\text{A}}] \rm Pr[C_{\text{B}}]=\eta_{A}\eta_{B}\,a^2$ and $\rm Pr[C_{\text{AB}}]=\eta_{\text{A}}\eta_{\text{B}}\,b$, the efficiencies cancel and one simply finds
\begin{equation}
  1-\frac{a^2}{b}=1-\frac{\rm Pr[C_{\text{A}}]\rm Pr[C_{\text{B}}]}{\rm Pr[C_{\text{AB}}]} = 1-\frac{CC_{\text{A}}CC_{\text{B}}}{N\cdot \rm CC_{\text{AB}}}.
\end{equation}
This expression is decreasing in $CC_{\text{A}}$ and $CC_{\text{B}}$ and increasing in $CC_{\text{AB}}$. Since the rounds are i.i.d., each of the sums in Eq.~\eqref{eq: RF_main2} is marginally binomial with corresponding parameters $(N,CC_\text{A})$, $(N,CC_{\text{B}})$ and $(N,CC_{\text{AB}})$ (they are not independent of each other, which is irrelevant for a union bound). Each of the three one-sided Clopper--Pearson statements
$CC_{\text{A}}\ge CC_{\text{A}}^{\rm lo}$, $CC_{\text{B}}\ge CC_{\text{B}}^{\rm lo}$, and $CC_{\text{AB}}\le CC_{\text{AB}}^{\rm up}$ fails with probability at most $\delta=\varepsilon/3$. By the union bound, all three hold simultaneously with probability at least $1-\varepsilon$. On this event, monotonicity gives
\begin{equation}
  \mathrm{RF}[\alpha]\le 1-\frac{CC_{\text{A}}CC_{\text{B}}}{N\cdot CC_\text{AB}} \le 1-\frac{CC_{\text{A}}^{\rm lo}\,CC_{\text{B}}^{\rm lo}}{N\cdot CC_{\text{AB}}^{\rm up}}.
\end{equation}
\end{proof}

The bound does not depend on the efficiencies $\eta_{\text{A}},\eta_{\text{B}}$, only on the factorized form of the click probabilities. Since $xy\le z$ always holds (Cauchy--Schwarz), on the event above $0\le CC_{\text{A}}^{\rm lo}\,CC_{\text{B}}^{\rm lo}\le CC_{\text{A}}\,CC_{\text{B}}\le CC_{\text{AB}}\le CC_{\text{AB}}^{\rm up}$, so the right-hand side automatically lies in $[0,1]$. For an ideal coherent source, $\mathbb{E}[\alpha^4]=\mathbb{E}[\alpha^2]^2$, i.e.\ $CC_{\text{A}}CC_{\text{B}}= CC_{\text{AB}}$, and the bound tends to $0$ as the confidence intervals shrink.\\

Table~\ref{rf_bound_table} lists the total integration time, count values from the measurement, as well as the corresponding confidence bounds. Taking $\varepsilon=10^{-9}$ and $\bar\mu=0.34$ for the actual QRNG experimental run, we obtained $\rm RF[\alpha]\le9.15419\times10^{-4}$ and $\rm Var[{\alpha}]\le3.11242\times10^{-4}$, which yields $h_{src}=4.07497\times10^{-3}$ bits per round. It is worth noting that with this particular data set $N$ was a derived quantity estimated using the integration time and laser pulse period as seen by the timetagger. This was done due to hardware limitations in terms of accessing the control electronics of the QRNG device: In principle, the exact value for $N$ can be trivially obtained by also feeding the laser pulse clock signal to the timetagger for counting. \\

The relations in Eq.~\eqref{eq: bound_proof1} hold up to relative corrections of order $\alpha^2$ (see the expansion of the click probabilities above), and were treated as exact here. 
More generally, if $\alpha^2\le\mu_{\rm max}$, the approximations can be removed, and the same confidence event gives a bound with a correction factor
\begin{equation}
 \mathrm{RF}[\alpha]\le e^{(\eta_A+\eta_B)\mu_{\rm max}}\Big(1-\frac{CC_A^{\rm lo}CC_B^{\rm lo}}{N\cdot CC_{AB}^{\rm up}}\Big) \leq e^{\mu_{\rm max}}\Big(1-\frac{CC_A^{\rm lo}CC_B^{\rm lo}}{N\cdot CC_{AB}^{\rm up}}\Big)
\end{equation}
Indeed, with $\mu=\alpha^2$ we obtain $\mathrm{RF}[\alpha]\le \mathrm{Var}(\mu)/b$ by H\"older. For the exact dependence of the click probabilities on the amplitude $f_{\eta_{\text{A(B)}}}(\mu)=1-e^{-\eta_{\text{A(B)}}\mu}$ in Eqs.~(\ref{eqapp: cl A}-\ref{eqapp: cl AB}), one has 
\begin{equation}
{\rm Pr}[C_{\text{AB}}]-{\rm Pr}[C_{\text{A}}]{\rm Pr} [C_{\text{B}}]=\mathrm{Cov}(f_{\eta_\text{A}}(\mu),f_{\eta_{\text{B}}}(\mu))
\end{equation}
For a copy $\mu'$ of the random variable $\mu$ one has $\mathrm{Cov}(f(\mu),g(\mu))=\tfrac12\,\mathbb{E}\big[(f(\mu)-f(\mu'))(g(\mu)-g(\mu'))\big]$, and  by the mean value theorem, $f_\eta(\mu)-f_\eta(\mu')=f_\eta'(\xi)(\mu-\mu')$ for some $\xi\in[0,\mu_{\rm max}]$, where $f_\eta'(\xi)=\eta\,e^{-\eta\xi}\ge\eta\,e^{-\eta\mu_{\rm max}}>0$.
Hence
\begin{equation}
  \mathrm{Cov}\big(f_{\eta_{\rm A}}(\mu),f_{\eta_{\rm B}}(\mu)\big)= \tfrac12\,\mathbb{E}\big[f_{\eta_{\rm A}}'(\xi)\, f_{\eta_{\rm B}}'(\xi')\,(\mu-\mu')^2\big] \ge\eta_{\rm A}\eta_{\rm B}\,e^{-(\eta_{\rm A}+\eta_{\rm B})\mu_{\rm max}}\,\mathrm{Var}[\mu],
\end{equation}
using $\tfrac12\mathbb{E}[(\mu-\mu')^2]=\mathrm{Var}[\mu]$. Moreover, since $1-e^{-s}\le s$, we have $\mathrm{Pr}[C_{\rm AB}]\le\eta_{\rm A}\eta_{\rm B}\,b$. Combining these with $\mathrm{RF}[\alpha]\le\mathrm{Var}[\mu]/b$ gives
\begin{equation}
  \mathrm{RF}[\alpha]\le\frac{\mathrm{Var}[\mu]}{b}
  \le e^{(\eta_{\rm A}+\eta_{\rm B})\mu_{\rm max}}\,\frac{\mathrm{Pr}[C_{\rm AB}]-\mathrm{Pr}[C_{\rm A}]\mathrm{Pr}[C_{\rm B}]}{\eta_{\rm A}\eta_{\rm B}\,b}
  \le e^{(\eta_{\rm A}+\eta_{\rm B})\mu_{\rm max}}\Big(1-\frac{\mathrm{Pr}[C_{\rm A}]\,\mathrm{Pr}[C_{\rm B}]}{\mathrm{Pr}[C_{\rm AB}]}\Big),
\end{equation}
where the last step uses $\eta_{\rm A}\eta_{\rm B}\,b\ge\mathrm{Pr}[C_{\rm AB}]$ and the non-negativity of the numerator. The right-hand side is decreasing in $\mathrm{Pr}[C_{\rm A}]$ and $\mathrm{Pr}[C_{\rm B}]$ and increasing in $\mathrm{Pr}[C_{\rm AB}]$. On the confidence event, $\mathrm{Pr}[C_{\rm A(B)}]\ge CC^{\rm lo}_{\rm A(B)}/N$ and $\mathrm{Pr}[C_{\rm AB}]\le CC^{\rm up}_{\rm AB}/N$, giving  the stated bound.\\ 

\begin{table*}
\renewcommand{\arraystretch}{1.5}   
\setlength{\tabcolsep}{10pt}  
\begin{ruledtabular}
\begin{tabular}{|c|c|c|c|}
Integration Time (ps) & $CC_{\rm A}\,\, (CC_{\rm A}^{\rm lo}) $ & $CC_{\rm B}\,\, (CC_{\rm B}^{\rm lo})$ & $CC_{\rm AB}\,\, (CC_{\rm AB}^{\rm up}) $ \\
\hline
$1930297085585600$ & $1\,886\,523\,803\,\,(1\,886\,260\,954)$ & $2\,486\,002\,486\,\,(2\,485\,702\,705)$ & $97\,180\,736\,\,(97\,241\,550)$
\end{tabular}
\end{ruledtabular}
\caption{Measured click count values and Clopper--Pearson bounds for the relative fluctuation of the source amplitude over some integration time, at total failure probability $\varepsilon = 10^{-9}$. The number of rounds $N$ is the integration time divided by the pulse period as seen by the timetagger clock (measured using the cross-correlation histogram). The coincidence count $CC_{\rm AB}$ integrates the cross-correlation histogram over one pulse period ($8\times5\,{\rm ns}$) at zero delay.}
\label{rf_bound_table}
\end{table*}

\subsubsection{BPSK source}
\label{app:bpsk_source_entropy}

For the binary phase-shift keying setup, separate laser-on and laser-off records were acquired using a DC-coupled ALPHALAS UPD-15-IR2-FC detector and a LeCroy SDA8330HD oscilloscope. Each record spans $24\,{\rm ms}$ at $20\,{\rm GS/s}$. Trapezoidal integration over consecutive $1\,{\rm ns}$ windows yields $N_{\rm cal}=24\times10^6$ average voltages $V_j$ per condition. We subtract only the laser-off mean and define
\begin{align}
    s_j &= V_j-\bar V_{\rm off},\qquad
    \bar s = \frac{1}{N_{\rm cal}}\sum_j s_j,\qquad
    u_j=s_j/\bar s,
    \nonumber\\
    \mu_j(\bar\mu)&=\bar\mu u_j,\qquad
    \alpha_j(\bar\mu)=\sqrt{\bar\mu u_j}.
    \label{eq:calibration_power_rescaling}
\end{align}
The corrected mean is $\bar s=36.35209\,{\rm mV}$ and all $s_j$ are positive; no rectification or dark-variance subtraction is applied. Here, a constant multiplicative detector gain cancels in $u_j$, whereas $\bar\mu$ is the operating mean photon number requiring an independent calibration, due to the need to characterize the added optical attenuation and losses in the path to the detector.

\begin{figure*}[t]
    \centering
    \begin{subfigure}[t]{0.48\textwidth}
        \centering
        \includegraphics[width=\linewidth]{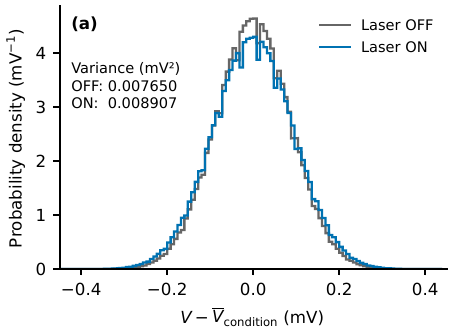}
    \end{subfigure}
    \hfill
    \begin{subfigure}[t]{0.48\textwidth}
        \centering
        \includegraphics[width=\linewidth]{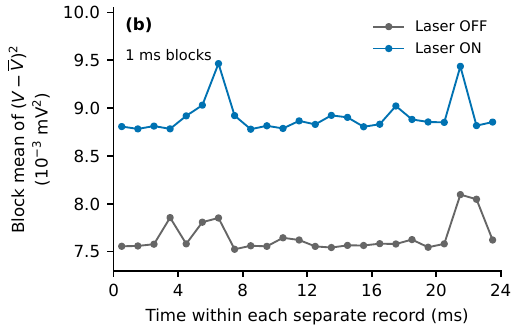}
    \end{subfigure}
    \caption{Pre-modulator DC calibration diagnostics. (a) Distributions of the $1\,{\rm ns}$ average voltages, each centered on its own full-record mean for display. The OFF and ON variances are $0.007650$ and $0.008907\,{\rm mV}^2$, respectively. (b) Second moments about those same full-record means, evaluated in consecutive $1\,{\rm ms}$ blocks. Time refers to position within each separate acquisition, not simultaneous ON/OFF measurements. For RF estimation only the OFF mean is subtracted from the ON voltages.}
    \label{fig:bpsk_dc_calibration}
\end{figure*}

The empirical amplitude RF is evaluated directly through the square root, without a small-fluctuation approximation:
\begin{align}
    \widehat R:=\widehat{\mathrm{RF}}[\alpha]
    &=\frac{\operatorname{Var}_{\rm emp}(\sqrt{s})}{\bar s}
    =1-\left(\frac{1}{N_{\rm cal}}\sum_j\sqrt{u_j}\right)^2
    \simeq1.68506\times10^{-6}.
    \label{eq:bpsk_dc_empirical_rf}
\end{align}
A joint delta-method calculation~\cite[Chap.~3]{vanderVaart1998} includes uncertainty in the laser-off mean and accounts for serial dependence using a Bartlett heteroskedasticity- and autocorrelation-consistent (HAC) covariance estimator~\cite{NeweyWest1987}, applied to $1\,\mu{\rm s}$ averages of the influence sequences with a $2\,{\rm ms}$ correlation horizon. The influence sequences describe the first-order contributions of the measurements to $\widehat R$. Treating the two acquisitions as independent gives approximate two-sided normal (Wald) confidence intervals at nominal confidence levels of 95\% and 99\%:
\begin{align}
    I_{95}&=[1.67047,\,1.69965]\times10^{-6},\nonumber\\
    I_{99}&=[1.66588,\,1.70423]\times10^{-6}.
    \label{eq:bpsk_dc_rf_intervals}
\end{align}
Displayed interval endpoints are rounded outwards. These intervals concern the population counterpart of the monitored statistic under the assumptions stated below. Figure~\ref{fig:bpsk_dc_calibration} shows the retained measurement noise and within-record variation.

For the intensity-only model, the empirical preparations are
\begin{equation}
    \widehat\rho_x(\bar\mu)=\frac{1}{N_{\rm cal}}
    \sum_j |(-1)^x\alpha_j(\bar\mu)\rangle
    \langle(-1)^x\alpha_j(\bar\mu)|.
    \label{eq:bpsk_empirical_source_states}
\end{equation}
Assuming the same intensity distribution for both phase settings, these states are related by a phase-flip unitary and have equal entropy. Thus, for equal input probabilities,
\begin{align}
    \widehat h_{\rm src}^{\rm BPSK}(\bar\mu)
    &:=\tfrac12 H(\widehat\rho_0)+\tfrac12 H(\widehat\rho_1)
    \nonumber\\
    &\le h_{\rm Gibbs}(\bar\mu\widehat R)
    =:b_{\rm emp}(\bar\mu),
    \label{eq:bpsk_empirical_source_bound}
\end{align}
using Eq.~\eqref{eq:calibration_thermal_bound}. There is no additional occupied-input probability factor for BPSK. Table~\ref{tab:bpsk_source_calibration} gives this plug-in thermal bound and its values at the upper endpoints $R_{U,95}$ and $R_{U,99}$ of the unrounded RF intervals. We denote the latter values by $b_{95}(\bar\mu):=h_{\rm Gibbs}(\bar\mu R_{U,95})$ and $b_{99}(\bar\mu):=h_{\rm Gibbs}(\bar\mu R_{U,99})$. The latter propagate only RF sampling uncertainty at fixed $\bar\mu$; they are not new numerical diagonalizations of $H(\widehat\rho_x)$ or certified physical-source entropy bounds.

\begin{table}[H]
    \centering
    \begin{ruledtabular}
    \begin{tabular}{cccc}
        $\bar\mu$ & $b_{\rm emp}$ & $b_{95}$ & $b_{99}$\\
        \hline
        $0.05$ & $2.10156$ & $2.11869$ & $2.12407$\\
        $0.07$ & $2.88492$ & $2.90841$ & $2.91579$\\
        $0.15$ & $5.90405$ & $5.95199$ & $5.96704$\\
        $0.25$ & $9.52962$ & $9.60683$ & $9.63108$\\
        $0.35$ & $13.05518$ & $13.16079$ & $13.19396$\\
    \end{tabular}
    \end{ruledtabular}
    \caption{Thermal bounds for the empirical DC intensity-only BPSK model. All bound entries are in units of $10^{-6}$ bits per protocol round and are rounded upwards. Columns 3 and 4 evaluate $h_{\rm Gibbs}$ at the upper endpoints of the approximate two-sided 95\% and 99\% RF intervals, respectively, with fixed $\bar\mu$. These are conditional sampling-uncertainty summaries, not security-certified physical-source bounds.}
    \label{tab:bpsk_source_calibration}
\end{table}

\end{document}